%% file: main.tex
\documentclass[aps,pra,reprint,superscriptaddress,amsmath,amssymb,longbibliography,floatfix]{revtex4-2}
\usepackage[T1]{fontenc}
\usepackage[utf8]{inputenc}
\usepackage{lmodern}
\usepackage{graphicx}
\usepackage{bm}
\usepackage{xcolor}
\usepackage[colorlinks=true,allcolors=blue!55!black]{hyperref}

\newcommand{\rr}{\raggedright\let\\\tabularnewline}
\newcommand{\EIG}{\mathrm{EIG}}
\newcommand{\h}{\textsuperscript{1}H}
\newcommand{\cc}{\textsuperscript{13}C}

\begin{document}
\raggedbottom

\title{\texorpdfstring{{\Large Beyond AI structure prediction}\\[3pt]
{\normalfont\large Resolving ambiguity with an adaptive Bayesian loop of NMR experiments}}%
{Beyond AI structure prediction: Resolving ambiguity with an adaptive Bayesian loop of NMR experiments}}

\author{Florin Teleanu}
\email[Corresponding author: ]{ft2287@nyu.edu}
\affiliation{Department of Chemistry, New York University, New York, New York 10003, USA}
\affiliation{ELI-NP, ``Horia Hulubei'' National Institute for Physics and Nuclear Engineering, Bucharest-Magurele, Romania}
\author{Kushal Seetharam}
\affiliation{Department of Physics, Harvard University, Cambridge, Massachusetts 02138, USA}
\author{Haribabu Arthanari}
\affiliation{Department of Biological Chemistry and Molecular Pharmacology, Harvard Medical School, Boston, MA 02115, USA}
\affiliation{Department of Cancer Biology, Dana-Farber Cancer Institute, Boston, MA 02115, USA}
\author{Alexej Jerschow}
\affiliation{Department of Chemistry, New York University, New York, New York 10003, USA}

\date{\today}

\begin{abstract}
Generative models and language-model agents now propose molecular structures directly from one-dimensional NMR spectra. When several candidates showing slightly different connectivity or stereochemistry fit the same spectra, more computation cannot supply the missing evidence. So we ask the following question: \textit{What experiment can decide among the candidates in the shortest time?} For every candidate, spin-dynamics simulations predict what a certain menu of short selective pulse sequences would show experimentally. The most informative one per spectrometer time is selected and run, and the results update the probability of each candidate by Bayes' rule. To demonstrate this principle, we simulate the chosen experiments and return their outcomes to the loop, which then selects the next experiment and repeats until one structure exceeds 99\% probability. The utility of this approach lies in the fact that both simulations and experiments are fast and focused on separating the candidates that remain. Furthermore, every change in confidence traces to a specific signal in a spectrum, thus preserving human interpretability. We tested this approach on ten ambiguous outputs of ChefNMR2, with follow-up spectra simulated at single-scan signal-to-noise ratios of 1000, 100, and 30. With the \h{} assignment known, the loop found the correct species in 98\%, 93\%, and 85\% of samples, in a median of about 0.7, 2, and 7~min, and a wrong one in at most 0.5\%. With the assignment unknown, as is often the case for real samples, it was still correct in 93\%, 87\%, and 80\% and wrong in at most 1.6\%. The remaining samples stayed undecided. Importantly, the correct structure must be among the candidates, because the loop can choose from a list but not repair it. Each settled case also leaves a structure with the spectra that decided it, which can feed back into the AI model providing a new training data stream, and a clear strategy for disambiguating and verifying data.
\end{abstract}

\maketitle

\section{Introduction}

Nuclear magnetic resonance (NMR) is the main tool for determining the structure of small molecules in solution, yet published structures are still revised regularly~\cite{nicolaou2005,rowlands2026}. Machine learning is changing how spectra are read. Early models predicted fragments and ranked structures from routine one-dimensional (1D) spectra~\cite{huang2021,alberts2023,hu2024}; current models generate complete structures by diffusion, spectral matching, evolutionary search, or language models~\cite{xiong2025chefnmr,jin2026nmrsolver,mirza2026,yang2026nmrtrans,su2025spectrallm}. 

ChefNMR2 combines a generative and a reasoning model and returns candidates with calibrated vote fractions, with 82.3\% top-1 accuracy on 2,031 molecules~\cite{xiong2026chefnmr2}. A team at Google couples language-model agents to a physics-guided NMR verifier and ranks the correct structure first in 19 of 20 cases~\cite{tavassol2026google}, and SpecDeck lets agents analyze raw spectra and link each claim to the signals behind it~\cite{runcie2026specdeck}. Other agents search the structure space with NMR tools~\cite{espejo2026,fang2026}. Agents have also reassessed 32 questioned natural product structures from published peak lists, reaching the proposed structure in every run for the clearest cases, but rarely are able to provide its stereochemistry, which the authors note would need NOESY or ROESY correlations and couplings~\cite{rowlands2026}. In another system, AI agents translate raw one- and two-dimensional spectra into structural constraints. A conventional program then generates all structures that satisfy these constraints, and the candidates are ranked. The correct structure ranked first in 69.5\% of 256 experimental datasets, while in most of the failures that could be examined, it was missing from the generated candidates, so no ranking could have recovered it~\cite{nainala2026ailsa}. Automation is advancing for large biomolecules too~\cite{pheasant}.

These AI prediction approaches share one limit: they interpret the spectra that they are given initially. If two regioisomers or epimers explain a peak list almost equally well, the data do not contain the answer, and a more confident model is not better evidence. Many NMR spectroscopists will, for good reason, not accept a structure on the word of an AI model alone; they ask which experiment proves it. The authors of these systems see the gap too: the Google team names targeted band-selective HMBC or selective NOE scans as a future possibility~\cite{tavassol2026google}, and SpecDeck's agents, where the data were insufficient, usually said so and proposed experiments to settle it~\cite{runcie2026specdeck}. What is missing is a calculation of which experiment is worth its time.

\begin{figure*}
\includegraphics[width=\textwidth]{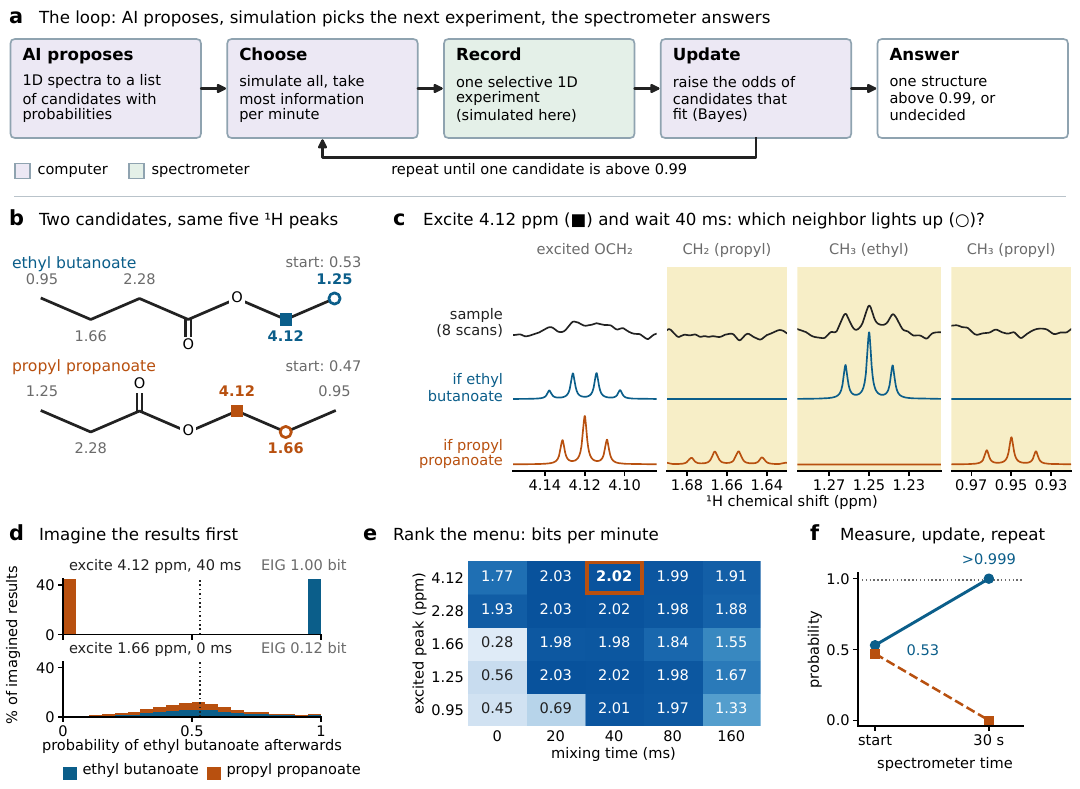}
\caption{\label{fig:loop}The closed loop and a worked example with two esters. (a)~One cycle. In this work the spectrometer step is simulated. (b)~Two C$_6$H$_{12}$O$_2$ candidates that place the same five \h{} multiplets (ppm) on different carbons. Squares: the OCH$_2$ group that is excited; circles: the neighbor that it reaches. Starting probabilities are illustrative. (c)~Selective TOCSY spectra after selective excitation at 4.12~ppm (40~ms, line width 1.5~Hz): the data the loop decided on, that is the simulated sample of ethyl butanoate with the noise of the eight scans it recorded at a signal-to-noise ratio of 5 per scan, and the noise-free prediction for each candidate. Shaded: the regions that tell the esters apart. The transferred magnetization leads to signal at the 1.25~ppm multiplet which stands 8 times the rms noise of the trace; the whole spectrum is Fig.~S1. (d)~Expected information gain (EIG) of two experiments, eight scans each: probability of ethyl butanoate after each of 6,000 imagined results, colored by the candidate that produced it; dotted line, the present value. An informative experiment pushes the results to one of the two ends (representing the molecule choice); by irradiating the peak at 1.66~ppm without mixing nothing is transferred and the question stays open. Even without mixing, exciting at 4.12~ppm would be worth 1.77 bits per minute, against 2.02 with 40~ms: the excited OCH$_2$ has the same total integral in both esters, but it is a quartet in one and a triplet in the other, and the 0.01-ppm bins used in this example resolve the difference. The ten cases below use one integral per multiplet and do not see its structure. (e)~EIG per minute for the whole experimental menu, at the best number of scans; the box marks the choice. The total experiment time is 30~s which includes eight scans and two dummy scans of 3.0~s each: 1.5~s recovery, 1.4~s acquisition, and 0.1~s for the pulse and mixing. (f)~Probabilities after each measurement; dotted line, 0.99.}
\end{figure*}

Here we propose a workflow that closes this gap between AI and experiment [Fig.~\ref{fig:loop}(a)]: \textit{AI proposes, physics predicts, the spectrometer decides}. The AI output is a starting opinion (prior), never a definite answer. At each step of the loop, a Bayesian algorithm, not an AI model, determines which experiment best separates the remaining candidates per unit of spectrometer time, using spin-dynamics simulations of each candidate. It chooses among selective 1D experiments, which excite a single multiplet and usually take seconds to minutes. The updated candidates' probabilities (posteriors) become the input for the Bayesian design of the next experiment until one candidate scores higher than 99\%. 

Adaptive measurement is not new. Bayesian experimental design dates to the 1950s~\cite{lindley1956,chaloner1995,rainforth2024}. Choosing each experiment by the expected fall in entropy over rival models, and repeating until one model is clearly superior, was set out by Box and Hill in 1967~\cite{boxhill1967}, and Chernoff had already based the sequential choice of experiments on information per unit cost~\cite{chernoff1959}. In protein NMR, experiments have been chosen adaptively on the spectrometer, for signal assignment~\cite{bahrami2012} and, by sequential Bayesian design, for exchange measurements~\cite{kasai2025}. Closest to our work, Gao \textit{et al.} trained a reinforcement-learning policy that chooses which modality (IR, \h{} or \cc{} NMR, or MS) to acquire next~\cite{gao2026adaptive}, and in the MolQuest benchmark language-model agents request whole spectra at a simulated cost~\cite{han2026molquest}. Our method designs experiments at the level of the pulse sequence: which multiplet to excite and detect, the type of transfer, the mixing time, and the number of scans. It predicts their outcomes by spin-dynamics simulation and ranks them by expected information per minute, so the choice of experiment requires no trained policy. After each experiment, it reports an explicit probability for every candidate, including stereoisomers.

The output of the loop is not just a score of the most likely structure, but a record an NMR spectroscopist can read. Each step names a specific experiment in ordinary spectroscopic terms, a selective TOCSY or NOESY on a named multiplet with its mixing time and number of scans, chosen because it maximizes the expected information per unit of spectrometer time. These are experiments an expert might well have proposed; what is new is that their relative value is quantified in advance rather than estimated by intuition, so the  information content per unit time is maximized. Human intuition can hardly guarantee such optimization when dozens of plausible experiments compete. The evidence is reported in the same language: a structure is accepted because an expected correlation appeared and an alternative one did not, each observation carrying a stated factor by which it favors one candidate over another. The spectroscopist can inspect every spectrum, disagree with any single step, and see how much the conclusion depends on it. The chain of thought from candidate list to final structure is therefore auditable experiment by experiment, so the responsibility for the assignment remains with the person qualified to take it, and our protocol accelerates and documents that judgment rather than replacing it.

Because every structure the loop settles comes with the experiments and the evidence that settled it, a laboratory running it unattended produces not only verified structures but a growing body of labeled, machine-readable spectra-to-structure cases, so that the same closed loop that resolves today's ambiguous compound supplies tomorrow's training data for the AI models that propose the candidates.

\emph{All selective follow-up spectra in this paper are simulated.} Measured spectra enter in two places: the 1D spectra from which ChefNMR2 proposed its candidates, and the published 2D spectra used in two retrospective tests of the update step.

\section{How the loop works}

\subsection{The idea of adaptive Bayesian design}

A physician who suspects one of two diseases orders the test whose result would allow to perform the most reliable differential diagnosis between them, weighed against its cost and time. After looking at the results, the physician chooses the next test to increase certainty. Adaptive Bayesian experimental design turns this habit into arithmetic. It needs a probability for each hypothesis, a model that predicts the result of each experiment under each hypothesis, and a score for how much an experiment is expected to teach. In the language of statistics this is sequential Bayesian hypothesis testing with a choice of experiment at each step, also called model discrimination~\cite{boxhill1967}. The probabilities compare the listed candidates with each other; they do not say whether the list is complete.

Let $p(m)$ be the present probability of candidate $m$, initially the vote fraction of the AI model. For experiment $e$, spin dynamics predicts the data $\bm\mu_e(m,\theta)$, where $\theta$ collects what is not known exactly: chemical shifts, $J$ couplings, distances, and the correlation time. Drawing many values $\theta_k$ from their uncertainty ranges and averaging over them, the probability of outcome data $\bm y$ is
\begin{equation}
p(\bm y\,|\,m,e)\simeq\sum_k w_{mk}\,\mathcal N\!\left[\bm y;\,\bm\mu_e(m,\theta_k),\,\sigma_{\rm noise}^2+\sigma_{\rm model}^2\right],
\label{eq:lik}
\end{equation}
where the weights $w_{mk}$ sum to one for each candidate and are updated together with $p(m)$. The term $\sigma_{\rm model}$ keeps the loop from trusting its simulations beyond their accuracy. After a measurement, Bayes' rule gives
\begin{equation}
p(m\,|\,\bm y,e)=\frac{p(\bm y\,|\,m,e)\,p(m)}{\sum_{m'}p(\bm y\,|\,m',e)\,p(m')} .
\label{eq:bayes}
\end{equation}
Candidates that predicted what was seen gain probability; the others lose it.

\subsection{How the expected information gain is computed}
\label{sec:eig}

The uncertainty that remains among the listed candidates is measured by the entropy $H=-\sum_m p(m)\log_2 p(m)$, in bits. One bit is the uncertainty between two equally likely structures, and zero bits means that one listed candidate holds all the probability, which is not proof that the list contains the correct one. The expected information gain (EIG) of an experiment is the average fall in this entropy that it will cause~\cite{lindley1956},
\begin{equation}
\EIG(e)=H\big[p(m)\big]-\mathbb E_{\bm y}\,H\big[p(m\,|\,\bm y,e)\big].
\label{eq:eig}
\end{equation}
Because the result $\bm y$ is not yet known, we imagine it, many times, before going to the spectrometer:
\begin{enumerate}
\setlength{\itemsep}{0pt}
\item Pick a candidate at random according to the present probabilities, pick one set of $\theta$, and simulate the experiment.
\item Add noise at the level expected for the chosen number of scans. This is one imagined result.
\item Treat it as real: apply Eq.~(\ref{eq:bayes}) and record how much the entropy dropped.
\item Repeat 150 to 600 times and average the drops.
\end{enumerate}
For two equally likely structures, a yes-or-no test that is correct 90\% of the time has $\EIG=0.53$ bit; a test whose result is the same for both has $\EIG=0$. The loop ranks experiments by $\EIG(e)/T_e$, where $T_e$ is the full duration, including recovery delays, dummy scans, and mixing. It runs the best one, updates, and ranks again. The rule looks one step ahead, so it finds the best next experiment by this measure and does not guarantee the shortest series. The loop ends when one candidate passes 0.99, or answers ``undecided'' when the top-ranked experiment promises under 0.005~bit or the time limit is reached.

\emph{What the predictions must get right.} The loop does not need accurate couplings or distances; it needs the qualitative predictions to be correct and the quantitative ones to carry honest error bars. A selective TOCSY asks whether two multiplets belong to the same coupled network, which follows from the proposed connectivity alone: vicinal couplings are drawn over their whole plausible range, identically for candidates that share a constitution, so a coupling predicted a few hertz off cannot by itself favor one structure (Sec.~\ref{sec:taxanecase}). A selective NOESY asks which protons can come close, and the distances act through the relative size of the transfers, which is why alternative conformers and ring shapes are carried in $\theta$. The spread on $\theta$ must be wide enough to cover the truth and width costs time, not accuracy, because predictions that overlap more make each experiment worth fewer bits. This holds best for parameters that are drawn identically for all candidates. Where candidates do not share a parameter, such as a distance, its assumed range also enters the evidence for each candidate.

\subsection{Worked example: which ester?}

For illustrative purposes, we pick the following scenario: ethyl butanoate (set as real structure) and propyl propanoate (set as rival candidate) have the same chemical formula. We assume that the routine peak list gives the same five \h{} signals for both, reported only as ``multiplet'' [Fig.~\ref{fig:loop}(b)]. We assign starting probabilities of 0.53 and 0.47 for illustration, an entropy of $H=0.997$ bit. (For the full peak list ChefNMR2 has no doubt and answers ethyl butanoate.) This example only shows the arithmetic and it's far form being a complex scenario: the OCH$_2$ group is a quartet in one ester and a triplet in the other, so a chemist could already tell them apart in a resolved 1D spectrum.

\emph{Step 1: find a question with two different answers.} In a selective TOCSY experiment~\cite{braunschweiler1983,kessler1986}, one multiplet is excited and its magnetization spreads along the chain of coupled protons, which the carbonyl group and the ester oxygen interrupt. If the OCH$_2$ group at 4.12~ppm is excited, transferred signal must appear at the methyl group at 1.25~ppm in ethyl butanoate, or the propyl chain at 1.66 and 0.95~ppm in propyl propanoate [Fig.~\ref{fig:loop}(c)].

\emph{Step 2: score all questions.} Two choices are made for this example, and nowhere else in this paper, so that a reader can check the deciding peak by eye: every experiment records at least eight scans, and among experiments within 2\% of the best rate the loop takes the one whose expected transferred signal is largest. The parameters a spectroscopist needs to select for the next experiment are the carrier frequencies of the selective pulses for exciting one of the five multiplets, five mixing times, and four scan numbers, thus 100 experiments. Each candidate is represented not by a single simulation but by 48 draws of its spin parameters, which carry the uncertainty of the prediction: the couplings are scattered about their predicted values with a standard deviation of 0.5 Hz, and the multiplet centers about the measured positions with 0.004 ppm. Each draw gives one predicted spectrum. The spread among these spectra reflects the uncertainty in the couplings, geometry, and dynamics, and it enters the likelihood together with the measurement noise. An experiment is therefore informative only to the extent that the candidates' predicted spectra differ by more than this combined uncertainty. Scoring the whole space costs 2,400 predicted spectra (2 candidates $\times$ 48 draws $\times$ 5 carrier frequencies $\times$ 5 mixing times), because the number of scans changes only the noise and the mixing times come almost free from the same diagonalization; the whole set takes about 1 min on four cores (Sec. \ref{spynach}). Exciting the 4.12~ppm peak with 40~ms of mixing time and eight scans in a selective TOCSY experiment sends almost every imagined result to 0 or 1, $\EIG=1.00$ bit; alternatively, exciting 1.66~ppm resonance without mixing period leads to no magnetization transfer, an experiment worth only 0.12 bit with five imagined results in six leaving the matter open [Fig.~\ref{fig:loop}(d)]. The chosen most informative experiment lasts 30~s and is worth 2.02 bits per minute against 2.03 for the best. With a single bit to win, the top of the menu is a tie: 17 of the 25 pairs of multiplet and mixing time come within 10\% of the best rate [Fig.~\ref{fig:loop}(e)], and the tie-break takes the clearest peak. The tie is real: the sampling error of the EIG is below 1\% (SI, Sec.~S11). For more complex molecules, where more than one bit is at stake, the ranking is sharp.

\emph{Step 3: measure and update.} We simulate the measurement for ethyl butanoate with eight scans at a signal-to-noise ratio of 5 per scan [Fig.~\ref{fig:loop}(c)]. The transferred magnetization from the 4.12~ppm multiplet appears at 1.25~ppm, eight times the rms noise of the trace, and nothing appears at 1.66 or 0.95~ppm, so the probability rises from 0.53 to above 0.999 and the loop stops after 30~s [Fig.~\ref{fig:loop}(f)]. Figure~S1 of the Supplementary Information shows the whole spectrum it is based on.

\emph{Step 4: repeat if needed.} Here one experiment settled it. Notably, the choice of the best next experiment depends strongly on SNR. For a signal-to-noise ratio of 2 one experiment is still enough, although the loop then excites 1.25~ppm instead and the peak it reads is at the edge of the noise (SI, Sec.~S3 and Fig.~S2).

\section{Results}

\subsection{A taxane with four candidates}
\label{sec:taxanecase}

\begin{figure*}
\includegraphics[width=\textwidth]{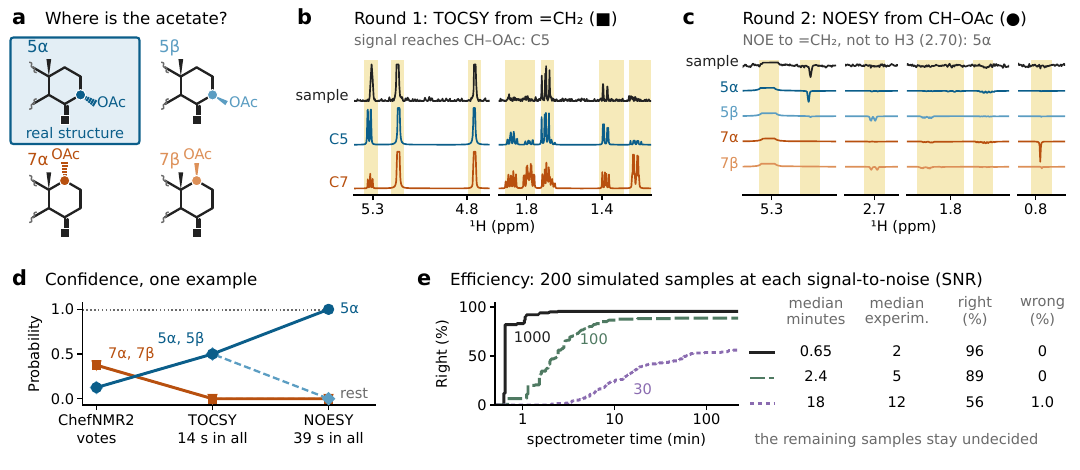}
\caption{\label{fig:taxane}Taxane-004: two selective experiments settle connectivity and configuration (all follow-up data simulated, 600~MHz). (a)~Ring~C of the four candidates. The reported structure is 5$\alpha$. (b,\,c)~The two experiments of a typical run, for the sample and for one typical prediction per candidate. The sample carries the noise of the run shown (SNR 1000, two scans); the predictions have none. Tall peaks, including the excited one, are clipped; shading marks the regions that are integrated. In (b), signal from the exocyclic =CH$_2$ reaches the CH--OAc proton at 5.31~ppm more strongly for the 5-acetate. In (c), the NOE of that proton separates the epimers. (d)~Probabilities after each round. (e)~Share of 200 simulated samples decided correctly within a given time, at three signal-to-noise ratios (one proton, one scan). Medians include undecided runs.}
\end{figure*}

The first realistic case is taxane-004 of the ChefNMR2 test set, 15-hydroxy-11(15$\to$1)\textit{abeo}-taxusin. From the measured 1D data, ChefNMR2 preferred the 7-acetate to the reported ("true") 5-acetate by 3:1. It predicts constitution only, so each regioisomer stands for two epimers whose votes we split equally, with the real 5$\alpha$ structure starting at 0.125. (Fig.~\ref{fig:taxane}) 

Predicted couplings are often wrong by a few hertz, and a loop that trusts them can become confidently wrong. The two-stage protocol for stereoisomers therefore puts selective TOCSY first, deciding \emph{connectivity only}: vicinal couplings are treated as unknown (0.5--13~Hz, the same draws for both epimers), so TOCSY cannot shift the balance between epimers. Selective NOESY~\cite{stott1995,stott1997} then decides \emph{configuration} from \h--\h{} distances in 3D models, a quarter of the weight going to other conformers and ring shapes.

In the example of Fig.~\ref{fig:taxane}, a 14-s TOCSY removes both 7-acetates and a 25-s NOESY separates 5$\alpha$ from 5$\beta$, moving the reported structure from 0.125 to above 0.999 in 39~s. Over 200 simulated samples per sensitivity, 96\% (95\% confidence interval 92--98), 89\% (83--92), and 56\% (49--63) were decided correctly at signal-to-noise ratios (SNR) of 1000, 100, and 30, in a median of 0.65, 2.4, and 18~min, with two wrong runs in 600, that is, fewer than 1\%. The 600 runs took about 3~min on four cores, including the simulation of all spectra, with TOCSY computed from the full isotropic-mixing Hamiltonian of the 10 coupled spins and NOESY from the Solomon equations for all 39 protons. With couplings of the samples in error by 3~Hz, the protocol made no wrong decision in 200 samples at SNR 1000, whereas a TOCSY-only loop that trusted predicted couplings made 31 (Table~S3).

\subsection{Ten ambiguous cases from ChefNMR2}
\label{sec:tencases}

\begin{figure*}
\includegraphics[width=\textwidth]{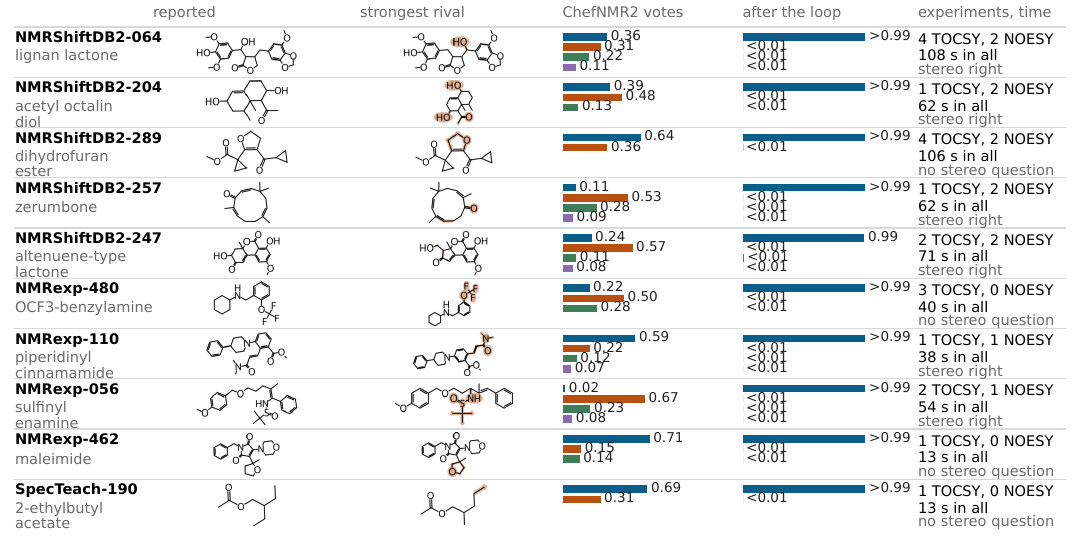}
\caption{\label{fig:cases}Ten cases in which ChefNMR2 had no clear winner. Columns: reported ("true") structure; strongest rival, with differences shaded; ChefNMR2 vote shares among the candidates kept, from measured 1D data; probabilities after one typical simulated run of the loop at SNR 1000; and the experiments used. Blue marks the reported structure, other colors mark its rivals. Stereoisomers of one constitution are added together in the bars.}
\end{figure*}

\begin{figure*}
\includegraphics[width=\textwidth]{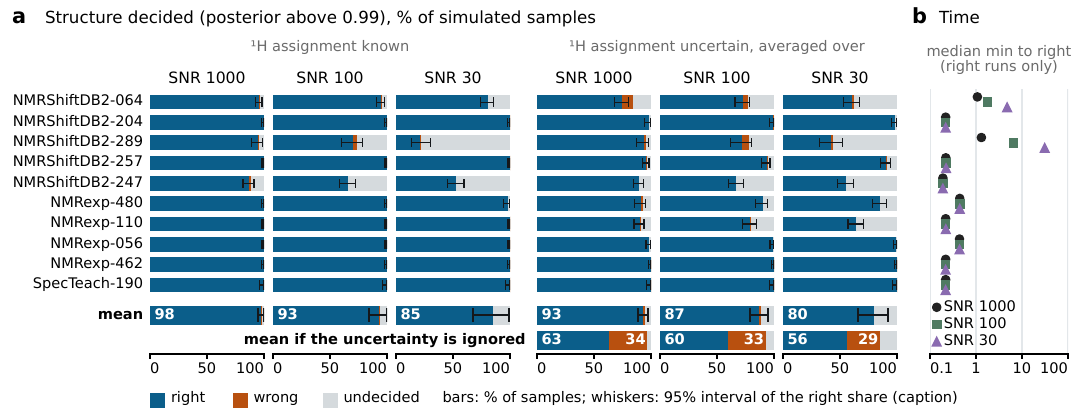}
\caption{\label{fig:perf}Performance on the ten cases of Fig.~\ref{fig:cases}, 100--200 simulated samples per case and condition. (a)~Outcome for the constitution. Left: the \h{} assignment is known. Right: the sample follows another plausible assignment, and the loop averages over 40 of them. Bottom row: mean if it ignores this uncertainty. (b)~Median spectrometer time until the correct structure passed 0.99, assignment known, correct runs only. Whiskers: 95\% intervals (mean: ten cases resampled).}
\end{figure*}

\begin{figure}
\includegraphics[width=\columnwidth]{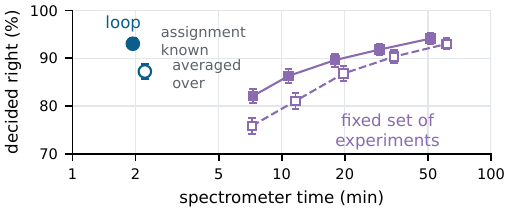}
\caption{\label{fig:tradeoff}What choosing buys: correct structure determination against median spectrometer time at SNR 100, mean of the ten cases. The fixed set always records the same experiments, one TOCSY and one NOESY on every signal; along its curve only the number of scans grows, so it buys signal-to-noise rather than choosing where to look, and is given 1 to 16 times the mean time of the loop. Bars: 95\% intervals.}
\end{figure}

To test the loop beyond one molecule, we ran ChefNMR2 on 67 molecules from its experimental test sets~\cite{xiong2026chefnmr2,chefnmr2repo} and kept all ten that met a fixed criterion for ambiguity: the runner-up rival candidate had at least one fifth of the winner's votes, and the reported ("true") structure had been proposed, which had the most votes in only five of the ten (SI, Sec.~S5, Fig.~\ref{fig:cases}).  Figure~\ref{fig:perf} rests on 14,850 simulated runs, with samples drawn from every candidate and not only from the reported one. Four molecules already known to be ambiguous were placed first in the screen, so the 67 are not a random sample.

With a known \h{} assignment, the loop chose the correct connectivity determination in 98\%, 93\%, and 85\% of samples at SNR 1000, 100, and 30 (means over the cases; single cases range from 66\% to 100\% at SNR 100), and a wrong one in 0.35\%, 0.50\%, and 0.10\% (95\% limit: 0.8\%); the rest stayed undecided [Fig.~\ref{fig:perf}(a)]. About 3\% of the runs ended too early, because only the top-ranked experiment was checked against the 0.005-bit limit; checking all raised the shares by 0.1 to 1.3~points (SI, Sec.~S1). Ten molecules are a small set: resampling them gives 95\% confidence intervals of 95--100\%, 84--100\%, and 67--99\% for the mean shares of 98\%, 93\%, and 85\% given above (SI, Table~S17). In these tests, each candidate in turn served as the true structure. In the subset where the reported structure was the true one, the loop found the correct constitution in 97.4\%, 91.4\%, and 80.0\% of samples, with at most 0.2\% wrong. Determining the full structure, including relative configuration, is harder: over samples from all candidates, 92\%, 81\%, and 62\% were correct, with at most 0.6\% wrong. Constitution alone usually took less than a minute [Fig.~\ref{fig:perf}(b)]. Of the structures accepted at 0.99 limit, 99.7\% were correct with the assignment known and 98.6\% with it averaged over (SI, Fig.~S16).

\textit{What does choosing adaptively the next experiment buy?} The plain alternative is a fixed set of selective experiments, one TOCSY and one NOESY on every signal. At SNR 100 the adaptive loop decided 93\% correctly in a median of 2~min, undecided runs included; the fixed set reached 90\% in 18~min, 92\% in 29~min, and 94\% in 51~min [Fig.~\ref{fig:tradeoff}]. Matching the loop thus takes between 8 and 16 times its mean time, because most signals say nothing about the difference between the candidates. This baseline consists of selective 1D experiments only; no conventional 2D experiments were simulated. Averaging over assignments about 4 times is enough, although with more wrong answers at SNR 30, and at SNR 1000 the choice saves only minutes. Random fixed set of experiments with the scan numbers typical of the loop took 1.5 to 2.4 times longer (SI, Sec.~S5 and Fig.~S3). The ranking finds the few good experiments, typically 2 of 26, but often not the single best. This loses 3 to 12\% of the bits per minute, against 64\% for a random choice.

Samples were also given errors that the predictions did not share. A wrong conformer, distance, or ring shape alone gave at most 1.6\% wrong constitutions, errors of 3~Hz in all vicinal couplings 3\%, and all three together 5\%. Configuration is more fragile: with the true ring shape missing, the full structure was wrong in 9\% of samples at SNR 1000 (0 to 31\% in single cases). Predicting many more shapes lowers this from 9.3 to 3.4\% at SNR 1000 and from 6.7 to 4.0\% at SNR 100. For one flexible molecule, 3D models built with RDKit\cite{rdkit} moved the share of right full structures by up to 14.5 points.

NMRexp-056 shows why a loop is preferable to more trust in the generator. The reported sulfinyl enamine received 2 of 97 votes, against 59 for its strongest rival. In simulated samples of the reported structure, the loop recovered it in 50 of 50 runs at every SNR (Fig.~S13). With 2 of 97 votes this structure lies below our 5\% cut-off and was listed only because we always include the reported one; a user without that knowledge would not have tested it. The two hardest cases, NMRShiftDB2-289 and -247, have rivals with nearly the same proton spin systems. Only NOEs help, and many low-SNR runs end undecided (Figs.~S8 and S10).

\subsection{The weak point: signal assignment}

The loop must know which multiplet belongs to which proton in each candidate. Our automatic assignment, from a shift model with a mean error of 0.21~ppm, was correct for 64\% of proton groups, and for all groups of a molecule in only 15 of 103, so we simulated samples whose true assignment was another plausible one. If the loop ignored this possibility, 34\%, 33\%, and 29\% of the samples at SNR 1000, 100, and 30 ended with a wrong constitution above 0.99. If it averaged Eq.~(\ref{eq:lik}) over 40 plausible assignments per candidate, wrong outcomes fell to 1.6\%, 1.5\%, and 0.5\%, with 93\%, 87\%, and 80\% correct [Fig.~\ref{fig:perf}(a)]. The full structure including relative configuration was then correct in 81.6\%, 67.8\%, and 52.2\% and wrong in 2.3\%, 2.9\%, and 0.5\%, with up to 11\% wrong in a single case (SI, Table~S17). We consider this averaging mandatory for real samples. Even so, the correct one was always among the 40 here; for a real sample, the AI predictor might miss it.

\subsection{The update step on measured spectra}

Two published data sets~\cite{runcie2026specdeck,zenododata} let us apply the update, though not the choice of experiments, to measured spectra. They contain conventional 2D spectra, not the selective experiments our loop would choose. From these spectra we read the intensities of the cross peaks that are expected to differ between the candidates, predicted the same intensities for each candidate, and updated the probabilities according to the agreement, as in the simulated cases. Neither test was blind, because we knew the published conclusions.

For taxane J-053, a thesis had placed a hydroxyl group at C6 and SpecDeck revised it to C7. We used eight cross-peak ratios from the measured COSY, HMBC, and NOESY spectra. From equal odds, the COSY alone gave 0.995 for C7, and adding HMBC and NOESY raised this above 0.9999. We then tested the configuration at C7. The measured couplings of the CHOH proton (10.4, 5.4, and 4.1~Hz) and its NOEs, compared with 3D models of the four possible epimers, gave 0.9998 for the 7$\beta$-hydroxyl that SpecDeck assigned (SI, Sec.~S7). For the chloropyrimidine AJK-070, we used the cross peaks of the measured HMBC. The update did not settle on the accepted regioisomer (0.35, against 0.64 for its rival): the peak expected to discriminate was hidden by a neighboring signal, and the preference also depends on the ring couplings assumed (SI, Sec.~S7). The update thus leaned toward the wrong isomer. SpecDeck's agent also assigned the wrong isomer from these spectra, calling its evidence weak, and the accepted structure rests on a downstream product~\cite{runcie2026specdeck}. We then asked in simulation which selective experiments would resolve this case. A selective HMBC and a selective NOESY, 86~min in total at the sensitivity of that sample, decide 82\% of simulated cases at a limit of 0.95, none of them wrongly (SI, Sec.~S7).

\section{Spin dynamics fast enough for the loop}
\label{spynach}
\begin{table}
\caption{\label{tab:speed}Speed. Top: the same problems run on the same machine (12-core, Apple M3 Pro, 36GB) in both Spinach through MATLAB and Spynach  (numbers from the Spynach benchmark suite~\cite{spynach}). Bottom: one draw of the TOCSY library with four mixing times on one processor core, by a general density-matrix simulation and by our block algorithm; both use Spynach. Numba acceleration could provide further speed up of calculations.}
\begin{ruledtabular}
\begin{tabular}{lrrr}
Benchmark & Spinach (s) & Spynach (s) & Gain\\
\colrule
Li-ion exchange & 2.57 & 0.59 & 4.3$\times$\\
Methylaziridine NOESY & 846 & 282 & 3.0$\times$\\
Strychnine NOESY, 22 \h & 113 & 69 & 1.7$\times$\\
Zero-field PF$_6^-$ & 51.8 & 42.4 & 1.2$\times$\\
\colrule
Selective TOCSY & general (ms) & block (ms) & Gain\\
\colrule
7 spins & 84 & 2.2 & 38$\times$\\
8 spins & 151 & 4.6 & 33$\times$\\
9 spins & 570 & 10 & 56$\times$\\
10 spins & 3110 & 40 & 77$\times$
\end{tabular}
\end{ruledtabular}
\end{table}

The loop is practical only if the predictions are ready when the first selective experiment can start: every candidate must be simulated for every experiment and for hundreds to thousands of parameter draws. The ten cases reported in Figs. \ref{fig:cases} and \ref{fig:perf} required 7.6~million predicted sets of integrals, which took only around 28 minutes on four cores. The simulations rest on Spynach~\cite{spynach}, developed by A.J.\ (\url{https://github.com/ajerschow/spynach}), a Python reimplementation of Spinach~\cite{hogben2011}, which helps in three ways (Table~\ref{tab:speed}).

First, on identical problems relevant to the present implementation Spynach was 1.2 to 4.3 times faster than Spinach (both non-GPU code), and the results agree to better than $10^{-10}$. Second, Spynach runs in the same Python process as the generator, the update, and the design step, so operators are built once and reused for all draws. Third, it allows algorithms made for the task: isotropic mixing conserves total $M_z$, so the problem splits into small blocks, diagonalized once per draw, after which every mixing time is almost free. As a result, the simulation is 33 to 77 times faster than a generic Spynach simulation of the same experiment (parity with both approaches was found to be within  $10^{-11}$).

Building the table of predicted spectra took 9 to 393~s per case on four cores with assignment averaging. It is done once, before the first selective experiment, and is not counted in the spectrometer times quoted here, although for the quickest runs it is the longer of the two. The decisions of a run then take about 1~s. Most of the gain comes from the block algorithm and not from the programming language. What faster simulation buys is mainly more parameter draws, and with them more accurate probabilities (SI, Sec.~S11). Overall, the code can definitely be further optimized for this task, and it can be expected that simulation time will not constitute a limiting factor in almost all cases.

\section{Advantages and limits}\label{sec:adv}

\begin{table*}
\caption{\label{tab:compare}What the loop adds to AI structure elucidation. Entries describe the published versions. The methods solve different parts of the problem: the first three can supply the candidates that our loop tests. Gao \textit{et al.} also report an explicit stop action, the effect of measurement cost, an ideal policy as a bound, and a test with the correct structure removed.}
\begin{ruledtabular}
\begin{tabular}{p{2.3cm}p{2.75cm}p{2.95cm}p{2.75cm}p{2.75cm}p{3.05cm}}
 & \rr ChefNMR2~\cite{xiong2026chefnmr2}& \rr Google agents~\cite{tavassol2026google}& \rr SpecDeck~\cite{runcie2026specdeck}& \rr Gao \textit{et al.}~\cite{gao2026adaptive}& \rr This work\\
\colrule
 \rr Main task& \rr propose structures from 1D NMR& \rr propose and verify structures from 1D NMR& \rr analyze and document existing spectra& \rr choose the next modality& \rr choose the next pulse experiment, test candidates\\[2.5pt]
 \rr New data requested& \rr no& \rr named as future work& \rr proposed by the agents, run by chemists& \rr whole spectrum (IR, NMR, MS)& \rr multiplet, transfer, mixing time, scans\\[2.5pt]
 \rr Basis of the choice& \rr --& \rr --& \rr --& \rr learned policy, relative costs& \rr bits per minute from spin physics, no training\\[2.5pt]
 \rr Form of confidence& \rr calibrated votes& \rr ranked list& \rr written argument linked to signals& \rr candidate ranking& \rr probability from a stated likelihood; may stay undecided\\[2.5pt]
 \rr Relative configuration& \rr no& \rr exploratory& \rr case by case& \rr not addressed& \rr yes, by selective NOESY\\[2.5pt]
 \rr Tested on measured data& \rr yes& \rr yes& \rr yes& \rr no, simulated& \rr only the update step; selected experiments simulated
\end{tabular}
\end{ruledtabular}
\end{table*}

Table~\ref{tab:compare} places the loop next to related systems. Its main advantages are:

\emph{New evidence instead of more inference.} The loop can break a tie that the 1D data cannot, and overturn a confident generator. \emph{Evidence that can be followed.} The record of a run is a sequence of short spectra, each with the question, the prediction of every candidate, the measured integrals, and the change in odds. A chemist can check each step against the stated integrals and odds, repeat it, or reject it. Not every deciding signal can be seen by eye: at two scans some are only found by integration over the multiplet. \emph{Informative minutes first.} Experiments are chosen by bits per minute, and the loop stops as soon as the question is settled. \emph{An honest ``undecided''.} In the ten cases with known assignment, runs without enough evidence ended undecided at least 5 times more often than wrong.

\emph{Configuration as well as constitution.} The NOESY stage reaches stereochemistry, which ChefNMR2 does not predict, although it needs the correct ring shape among the predictions. \emph{Tolerance of imperfect predictions.} Couplings, conformers, and correlation times are averaged over, not assumed (Sec.~\ref{sec:eig}). \emph{Independence from the generator.} Any source of candidates with weights will do: a diffusion model, an agent, a database, a chemist, or DP4 and DP5 probabilities~\cite{smith2010,howarth2022}.

\emph{When to use it.} The usual answer to an ambiguous 1D spectrum is a set of 2D experiments, and it has become fast: NOAH supersequences nest five in one measurement~\cite{kupce2017noah}, and later ten, in 10~min at 50~mM~\cite{kupce2021}. PANACEA adds the carbon skeleton~\cite{kupce2008}, at very low sensitivity~\cite{kupce2021}. Such a package needs no candidates, is the natural first step with enough sample, and may settle several of our ten cases, a comparison that we did not simulate. The loop is for what is left: a tie that survives, a sample too dilute for a full set, or an automated queue. The generator used here also reads \cc{} shifts, and a sample that gives a 1D \cc{} spectrum will often allow an HSQC too. 

The main limit is that samples and predictions come from the same family of models, so the error rates reported here are best cases. The few measured spectra bear this out: of two cases, neither with selective 1D spectra, J-053 ended on the accepted structure, and that between two candidates, while AJK-070 stayed undecided. The pulses are ideal, and zero-quantum artifacts~\cite{thrippleton2003}, impurities, and overlap of the excited multiplet will cost time and accuracy. 

Above all, the correct structure may not be on the list. To test this, we removed it from eight of the ten cases; the other two would have been left with a single candidate. The loop then accepted a wrong structure at the 0.99 limit, without a misfit warning, in 56\% of runs (these runs used new samples and the version of the loop meant for measured spectra, which averages over assignments). Raising the limit to 0.999 and requiring three further NOESY spectra reduced this to 31\%, and adding a ``none of these'' hypothesis reduced it to 27\%. The price is that the correct structure, when listed, was accepted in 75\% of runs instead of 89\% (SI, Sec.~S10). ChefNMR2 missed the reported structure for 17 of the 67 molecules screened, so we estimate that a user of the whole chain would be confidently wrong in roughly 15\% of samples at 0.99 and 8\% under the stricter rule, and correct in 66\% and 56\%, which means that about 19\% and 12\% of the accepted structures would be wrong (SI, Sec.~S11). Against this stands a modest gain on an unselected list: only 5 or 6 of the 67 molecules had the reported structure on the list but not in first place. The stricter limit should become standard, but it is no cure: a close relative of the correct structure can explain the spectra almost as well. The rule also has a blind spot: on exactly duplicated candidates, which no experiment can tell apart, a NOESY-only menu still passed 0.99 in 2 of 100 runs and a TOCSY-only menu reached 0.89, against an honest ceiling of 0.5 (SI, Sec.~S11). The probabilities also carry a sampling error, because each candidate is represented by a finite number of parameter draws. With five sets of draws and the same data, the log-odds of the reported structure had a median standard deviation of 1.3 natural-log units, against 4.6 between even odds and 0.99. Repeating the ten-case study with a new set left the rates in place: 97.8\%, 92.9\%, and 85.8\% correct with the assignment known, against 97.8\%, 93.1\%, and 85.2\%, and 92.6\%, 87.2\%, and 78.6\% with it averaged, against 93.2\%, 87.2\%, and 79.6\%. At most 0.5\% and 1.5\% were wrong. Single runs are less stable: 2 to 6\% (known) and 9 to 12\% (averaged) ended differently, and up to 1.7\% of the averaged runs accepted another constitution. A single result should therefore be confirmed with a second set of draws (SI, Sec.~S11).

\section{Conclusion}

AI models have become good at proposing structures from NMR spectra. What they cannot provide is evidence that is not in their input. This issue becomes particularly hard to tackle in the case of non-unique mappings. Here we describe a loop that treats the AI model's output as hypotheses and uses spin physics to predict which specific experiment can separate remaining candidate structures best until the certainty threshold for structure determination is reached. We show that this approach can be implemented reliably when the correct structure is among the  candidates even in the presence of spectral assignment errors. The prediction-test loop would also be useful beyond the single sample: each settled case leaves behind a structure together with the spectra that decided it, so a loop in routine use generates exactly the labeled data that structure generators are short of. These labels carry the error rate of the whole chain, so only structures that pass the stricter rule, or that were confirmed independently, should feed back. Moreover, the candidate list the loop chooses from can itself be improved by the cases it has already closed. Seen this way, the loop is an alternative to scale: instead of a training set large enough to make every structure unambiguous, a small one suffices if the missing evidence can be acquired autonomously, one short experiment at a time. As a perspective, existing AI structure generators see only $^1$H and $^{13}$C, so candidates that differ at a nitrogen or halogen are indistinguishable to them\cite{Kliuev_Smirnov_Losev_Afanasyev_Chusov_2026}. An experiment that probes the connectivity of the quadrupolar nucleus, such as double resonance spin-locking approach \cite{Teleanu_Zou_Korenchan_Jerschow_2026,Skrynnikov_Lienin_Brüschweiler_Ernst_1998}, would add further unique evidence that is simply absent in training data. The procedure described here further represents a pathway to establishing an autonomous training data stream. 

\section*{Methods summary}

Predictions are for 600~MHz. TOCSY transfer is computed with the full isotropic-mixing Hamiltonian, in the ten-case study for the nine spins closest to the excited group, and NOESY with the Solomon equations %
and the full relaxation matrix, so spin diffusion is included; both agree with direct Spynach simulations. The TOCSY model leaves out relaxation during the mixing; repeating the ten-case study with dipolar relaxation included changed no result beyond sampling error for molecules of this size, though it must be included for larger or more slowly tumbling ones (SI, Sec. S2). The same holds when only the samples relax and the predictions do not. For the larger taxane-004, however, this mismatch weakens the transferred TOCSY signals by 24--52\%, and a single TOCSY then settles the acetate position in 87\% instead of 97\% of samples at SNR 1000 and in 61\% instead of 84\% at SNR 100, with no wrong decision. Predictions for real samples should therefore include relaxation. Apart from the introductory examples of Table~S2, which use 0.01-ppm bins, the data are integrals over multiplet regions. SNR is the peak height of a one-proton singlet over the rms noise in one scan.

\begin{acknowledgments}
We thank Ilya Kuprov for useful discussions. F.T. acknowledges funding from National Medical Project MySMIS 326475 and Project ELI-RO/RDI/2024/14 SPARC funded by the Institute of Atomic Physics (Romania). K.S. acknowledges funding from the National Institute of Health, award no.\ KGM163098A. A.J. acknowledges funding from the US National Science Foundation, award no.\ CHE 2505792, and an award from the ACS PRF, 68117-ND6, as well as an unrestricted gift from Google. The ChefNMR2 test sets and checkpoints and the SpecDeck data (CC BY 4.0) were made public by their authors.

\emph{Use of AI tools.} Claude (Anthropic), an AI assistant, was used under the direction of the authors to write the code of the design loop, to run the simulations and analyses, to search the literature, to prepare the figures, and to draft an initial version of the text. The authors reviewed the content and take full responsibility for it.
\end{acknowledgments}

\section*{Data and code availability}
We used Spynach 0.4.0 (MIT license) from the fork \url{https://github.com/teleanuflorin/spynach}. Code, case files, and simulated runs, with web pages that replay taxane-004 and the ten cases, are at \url{https://github.com/teleanuflorin/closed-loop-nmr}. The loop there may now add scans to an experiment that it has already run; the option \texttt{-{}-once} restores the rule used for all results in this paper.

\bibliography{refs}

\end{document}


\title{Supplementary Information\\[4pt] \texorpdfstring{{\Large Beyond AI structure prediction}\\[3pt]
{\normalfont\large Resolving ambiguity with an adaptive Bayesian loop of NMR experiments}}%
{Beyond AI structure prediction: Resolving ambiguity with an adaptive Bayesian loop of NMR experiments}}

\author{Florin Teleanu}
\email[Corresponding author: ]{ft2287@nyu.edu}
\affiliation{Department of Chemistry, New York University, New York, New York 10003, USA}
\affiliation{ELI-NP, ``Horia Hulubei'' National Institute for Physics and Nuclear Engineering, Bucharest-Magurele, Romania}
\author{Kushal Seetharam}
\affiliation{Department of Physics, Harvard University, Cambridge, Massachusetts 02138, USA}
\author{Haribabu Arthanari}
\affiliation{Department of Biological Chemistry and Molecular Pharmacology, Harvard Medical School, Boston, MA 02115, USA}
\affiliation{Department of Cancer Biology, Dana-Farber Cancer Institute, Boston, MA 02115, USA}
\author{Alexej Jerschow}
\affiliation{Department of Chemistry, New York University, New York, New York 10003, USA}
\date{\today}
\maketitle

\noindent All selective follow-up spectra described here are simulated. The measured data are the 1D peak lists given to ChefNMR2 and the published spectra analyzed in Sec.~\ref{sec:real}.

\section{Algorithm}
\label{sec:alg}

\textbf{Representation.} Each hypothesis $m$ (a constitution or one of its stereoisomers) is represented by $K$ parameter draws $\theta_{mk}$ (``particles''). Their joint weights start at $W_{mk}=p(m)/K$. The spectra $\bm\mu_e(m,\theta_{mk})$ of all particles for all experiments $e$ are computed once and stored in a library.

\textbf{Likelihood.} The data $\bm y$ are the integrals of the multiplet regions (or, in the introductory examples, 0.01-ppm bins). With $N_s$ scans and single-scan noise $\sigma_1$, the variance of a data point is
\begin{equation}
\sigma^2=\sigma_1^2/N_s+\sigma_{\rm abs}^2+(\sigma_{\rm rel}\,\mu)^2 ,
\end{equation}
where $\sigma_{\rm abs}$ and $\sigma_{\rm rel}$ describe errors of the simulation model (Table~\ref{tab:menu}). The bin-based examples use a constant model error of 0.002 of one proton integral per bin.

\textbf{Expected information gain.} For $S$ imagined measurements we draw a particle $s=(m_s,k_s)$ from $W$ and noise $\bm z_s$, set $\bm y_s=\bm\mu_e(s)+\sigma_{\rm noise}\bm z_s$, and compute
\begin{equation}
q_s(m)\propto\sum_{k:\,(m,k)\neq s} W_{mk}\,p(\bm y_s\,|\,\theta_{mk},e),\qquad
\widehat{\mathrm{EIG}}(e)=H\Big[\sum_k W_{mk}\Big]-\frac1S\sum_{s=1}^{S}H[q_s].
\end{equation}
The particle that generated $\bm y_s$ is left out of its own sum, since a perfect match with itself would overstate the gain. The same draws and noise serve all experiments of a step, which reduces the scatter of their ranking. We used $S=600$ for the introductory examples and $S=150$ for the ten cases. In the two-stage protocol up to 300 particles per hypothesis rank the experiments; the update uses all of them.

\textbf{Decision and update.} The loop runs the experiment with the largest $\widehat{\mathrm{EIG}}(e)/T_e$, where
\begin{equation}
T_e=(N_s+N_{\rm dummy})\,(d_1+t_{\rm pulse}+t_{\rm mix}+t_{\rm acq}).
\end{equation}
It then multiplies $W_{mk}$ by the likelihood of the data and normalizes. It stops when a hypothesis exceeds 0.99, when the experiment ranked first promises less than 0.005~bit (not used in the introductory examples), or when the time limit is reached (no new experiment after 1~h; 30~min of measurement in the introductory examples). An experiment that has started is always completed, so that single runs can last longer than the limit. The 0.005-bit limit was applied only to the option (experiment and number of scans) ranked first by information per minute. A short option that promises almost nothing can take this place and end the run, although a longer one would still help. To measure the effect, the ten-case study with known assignment (Sec.~\ref{sec:ten}) was run twice on the same samples, once with this rule and once with all options below the limit left out before the ranking. Of 4,950 runs, 146 (3\%) went differently, nearly all of them longer. The shares of right constitutions rose from 98.0, 92.7, and 85.4\% at SNR 1000, 100, and 30 to 98.1, 92.8, and 86.7\%, and those of right full structures from 91.8, 80.1, and 62.3\% to 92.2, 81.3, and 65.0\%. The shares of wrong constitutions did not change, and the median times were 0.66, 2.0, and 7.4~min instead of 0.66, 1.9, and 6.9~min. The fixed set of Fig.~\ref{fig:choice} still needs between 8 and 16 times the mean time of the loop at SNR 100. The corrected rule was not tested with averaged assignments or in the other studies; the program behind Sec.~\ref{sec:none} already compares every experiment with the limit. All other numbers for taxane-004 and the ten cases are those of the original rule. In all runs of this paper an experiment is measured at most once. The code in the repository may now also add scans to an experiment that it has already run; the option \texttt{-{}-once} restores the rule used here.

\textbf{Two-stage protocol for stereoisomers.} Stage~1 uses selective TOCSY only, with vicinal couplings drawn uniformly from 0.5 to 13~Hz and allylic couplings from $-3$ to 0~Hz, and with the same draws for all stereoisomers of a constitution. TOCSY can therefore change only the odds between constitutions. At most four TOCSY experiments are run. Stage~2 uses selective NOESY, which does not depend on $J$, to decide between stereoisomers and to check the constitution again. A quarter of the NOESY particles use a random other conformer or ring shape.

\section{Experiment models and validation}
\label{sec:models}

\begin{table}[h]
\caption{\label{tab:menu}Selective 1D experiments in the library (600~MHz). $t_{\rm pulse}=60$~ms, selective bandwidth 30~Hz, line width 1.5~Hz. The last two columns give the reference calculation made with Spynach and the largest difference per proton.}
\begin{ruledtabular}
\begin{tabular}{llllll}
Type & Transfer & Delays (ms) & $\sigma_{\rm abs}$, $\sigma_{\rm rel}$ & Reference & Difference\\
\colrule
TOCSY & isotropic mixing, $J_{\rm HH}$ & 20, 40, 80, 160 & 0.01, 0.15 & density matrix, 5 spins & $3\times10^{-12}$\\
NOESY & cross relaxation, $r^{-6}$ & 200, 400, 800 & 0.002, 0.2 & Redfield, 3 \h{} & $5\times10^{-4}$\\
HSQC & INEPT, $^1J_{\rm CH}$ & 3.45 & 0.02, 0.15 & density matrix, 3 \h{} + \cc & 0.002\\
HMBC & INEPT, $^{2,3}J_{\rm CH}$ & 40, 60, 80 & 0.03, 0.25 & density matrix, 3 \h{} + \cc & 0.002\\
\end{tabular}
\end{ruledtabular}
\end{table}

\textbf{TOCSY.} The magnetization $\sum_j w_j I_{jz}$, with weights $w_j$ from the excitation profile, evolves under the full isotropic Hamiltonian $2\pi\sum_{i<j}J_{ij}\,\bm I_i\!\cdot\!\bm I_j$. This Hamiltonian commutes with total $I_z$, so it is diagonalized block by block. The transfer to $I_{kz}$ at any mixing time follows from the same eigenvectors. In the ten cases, the nine spins that the magnetization reaches first are kept for predictions, and ten for the simulated samples. The truncation error (0.001--0.025~rms, growing with the mixing time) is included in $\sigma_{\rm abs}$ (0.01, 0.01, 0.017, and 0.03 at 20, 40, 80, and 160~ms).

\textbf{NOESY.} The Solomon equations~\cite{solomon1955} are solved with the full relaxation matrix of all C--H protons, with a rigid isotropic rotor and an additional leakage rate. Spin diffusion is thus included. The correlation time is uncertain by a factor of two (log-normal width 0.7). An earlier version with a narrow prior of 30\% was confidently wrong in 11 of 40 stress tests. The agreement with Redfield theory in Table~\ref{tab:menu} holds at $\tau_c=0.13$~ns; at 2~ns the difference is 0.012.

\textbf{Relaxation.} We tested both models on six-proton fragments of the $5\alpha$ and $7\beta$ acetates of taxane-004, with the full Redfield superoperator, chemical shifts, and $J$ couplings in Spynach; the other protons entered as additional relaxation. For NOESY (400 and 800~ms, $\tau_c=0.13$--2~ns) the Solomon equations differed by less than 0.001 per cross peak. For TOCSY (DIPSI-2, 10~kHz, 160~ms, excitation at 5.17~ppm) relaxation at $\tau_c=0.13$~ns lowered the transferred signals by 24--52\%, more than the allowed relative error of 15\%. We then scaled the signals of 400 simulated samples by these losses and left the predictions unchanged. One such TOCSY gave no confident wrong assignment of the acetate position (C5 or C7) at an SNR of 1000 or 100, but it reached 0.99 less often: in 87\% instead of 97\% of the samples at 1000, and in 61\% instead of 84\% at 100. The times in this work, which leave out this loss, are therefore probably somewhat optimistic. For slower tumbling (2~ns) the loss is 75--93\%, and relaxation must be included in the TOCSY predictions. The smaller molecules of the ten-case study lose less. There the same mismatch, relaxation in the samples and not in the predictions, changed no share of right constitutions beyond sampling error: 98.1, 93.1, and 85.7\% at SNR 1000, 100, and 30 with the assignment known, against 98.0, 92.8, and 85.4\% without relaxation in the same rerun, and 93.3, 87.1, and 78.0\% against 92.8, 86.9, and 78.6\% with averaged assignments. At most 1.5\% were wrong.

\textbf{Selective HSQC and HMBC.} One \h{} multiplet is inverted selectively within the INEPT echoes together with a \cc{} inversion pulse, and the same multiplet is detected. The partner carbons are encoded by a fixed evolution time $t_1$, with signal $\sum_{\rm C}\sin^2(\pi J\Delta)\cos[2\pi(\nu_{\rm C}-\nu_0)t_1]$. These experiments are used only in Table~\ref{tab:mixed} and for AJK-070. Suppression of protons bound to \textsuperscript{12}C is assumed to be perfect.

\textbf{Geometries and couplings.} Conformers were generated with RDKit~\cite{riniker2015} (version 2025.9.6 for the ten cases) and ranked with MMFF94s energies~\cite{halgren1996}. Vicinal couplings follow the Haasnoot equation~\cite{haasnoot1980}. Parameter uncertainties are 0.004~ppm for shifts (centers are measured), 4~kJ/mol for conformer energies, and a log-normal width of 0.2 for $r^{-6}$.

\textbf{Sensitivity.} SNR is the peak height of a one-proton singlet divided by the rms noise in one scan. SNR values of 1000, 100, and 30 were studied. The noise of an integral follows from white noise over the width of its region.

\section{Introductory examples: adaptive against random choice}
\label{sec:intro}

These examples use selective TOCSY alone, predicted couplings, 0.01-ppm bins, and low sensitivity: a signal-to-noise ratio of 5 per scan for the esters of the main text, and lower values to show what happens when the signal almost disappears. The ester menu is described in the main text, and the ester rows below keep its two choices: at least eight scans per experiment, for both the adaptive and the random runs, and the tie-break within 2\% of the best rate for the adaptive ones. The acetate case (SpecTeach-190) contains three constitutions with ChefNMR2 votes of 0.657, 0.313, and 0.030. The taxane case contains the 7- and 5-acetates of taxane-004 without stereochemistry (0.75 and 0.25). To test the value of the EIG, we repeated each case with experiments drawn uniformly at random from the same menu, with the same update and the same stopping rule.

\begin{table}[h]
\caption{\label{tab:random}Adaptive choice (largest EIG per minute) against random choice from the same menu. Samples follow the reported structure. Time is the median (90th percentile) in minutes until the end of the run, with a limit of 30~min. Runs: 20--60 adaptive, 500--2000 random. The ester rows use the menu of the worked example, with at least eight scans.}
\begin{ruledtabular}
\begin{tabular}{lcccccc}
 & & \multicolumn{2}{c}{Adaptive} & \multicolumn{2}{c}{Random} & Ratio of\\
Case & SNR & right/wrong (\%) & time & right/wrong (\%) & time & medians\\
\colrule
Two esters & 5 & 100/0 & 0.49 (0.49) & 98.2/1.8 & 1.7 (3.4) & 3.4\\
Two esters & 2 & 100/0 & 0.49 (0.49) & 99.5/0.5 & 2.2 (4.7) & 4.5\\
Two esters & 0.3 & 100/0 & 8.1 (14) & 65/0.4 & 25 (32) & $>3.1$\\
Three acetates & 0.3 & 100/0 & 1.7 (2.4) & 99.8/0.1 & 5.8 (14) & 3.5\\
Taxane, two regioisomers & 2 & 100/0 & 0.66 (1.6) & 97.6/2.4 & 5.8 (11) & 8.8\\
\end{tabular}
\end{ruledtabular}
\end{table}

\begin{figure}[h]
\includegraphics[width=\textwidth]{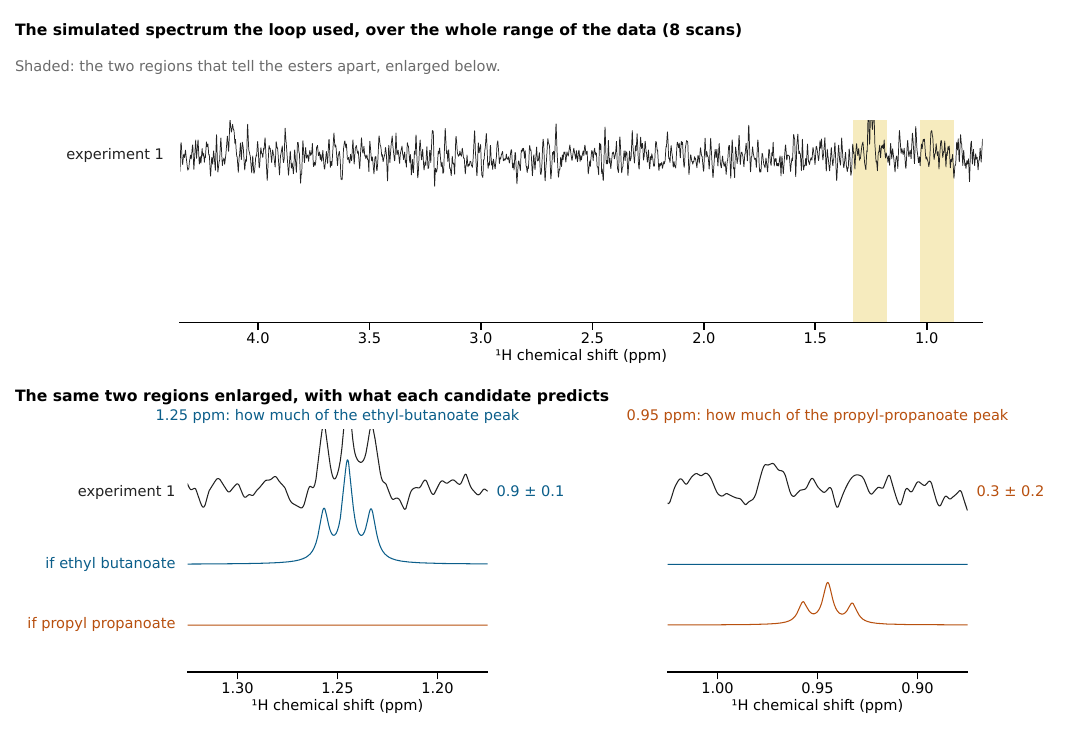}
\caption{\label{fig:ester}The data on which the loop decided in the ester example of the main text: one selective TOCSY experiment (4.12~ppm, 40~ms, eight scans, SNR~5 per scan) of the simulated sample, ethyl butanoate. The loop works with integrals over 0.01-ppm bins from 0.75 to 4.35~ppm. The trace is not those numbers but a reconstruction of them as a spectrum: the lineshape of the true structure, noise added in the FID at the level of eight scans, and 2~Hz of extra line broadening, adjusted so that the average of the trace over every bin is the number the loop used, to within 3\% of the noise. Below: the two regions that tell the esters apart, enlarged, with the predicted spectra. The numbers give the amount of the predicted peak found by least squares over the bins of that region, where 1 is the predicted amount and 0 is none, $\pm$ one standard deviation of the noise; the update itself uses all bins. The transferred multiplet at 1.25~ppm stands 8 times the rms noise above the baseline and the fit finds $0.9 \pm 0.1$ of it, while 0.95~ppm, where the rival would show its peak, gives $0.3 \pm 0.3$. Figure~1(c) of the main text shows four narrow windows of this same spectrum.}
\end{figure}

\begin{figure}[h]
\includegraphics[width=\textwidth]{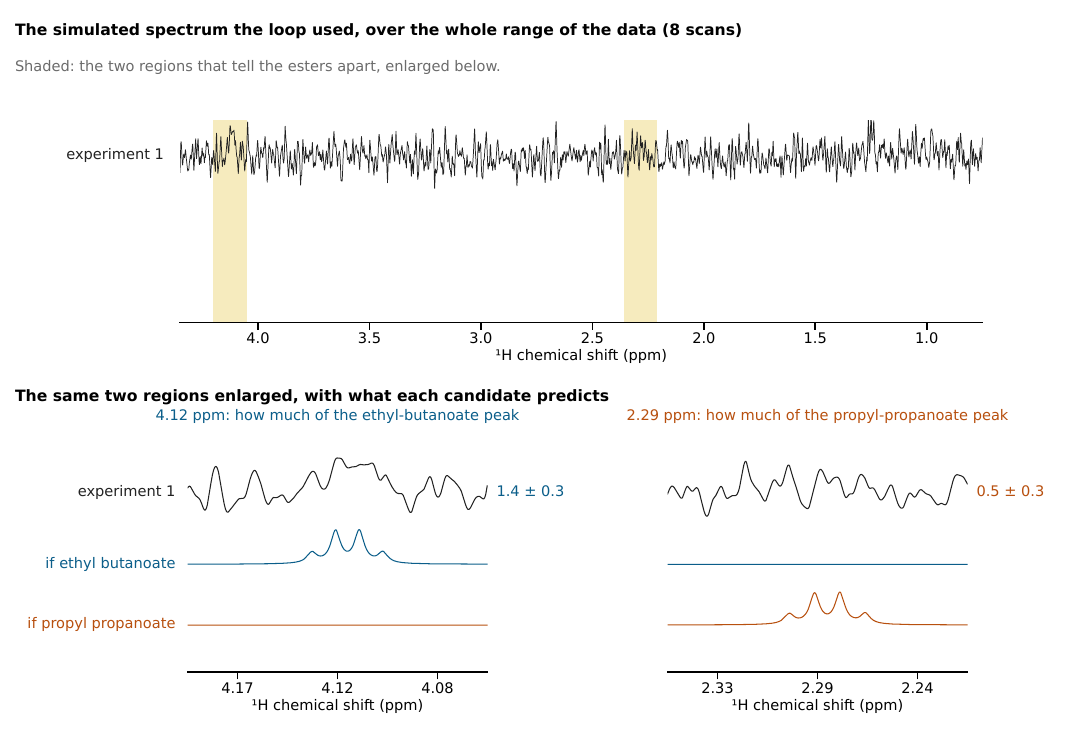}
\caption{\label{fig:ester2}The same example at four times less signal. One selective TOCSY experiment (1.25~ppm, 40~ms, eight scans, SNR~2 per scan) of the simulated sample, drawn and fitted as in Fig.~\ref{fig:ester}; with eight scans the loop excites the other methyl group and still finishes in one experiment, raising the probability of ethyl butanoate from 0.53 to above 0.999 in 30~s. Here no trace settles anything by eye: the transferred peak at 4.12~ppm stands less than three times the rms noise, and it is the fit over the whole multiplet, $1.4 \pm 0.3$ of the ethyl-butanoate peak against $0.5 \pm 0.3$ of the propyl-propanoate peak at 2.29~ppm, that decides.}
\end{figure}

At SNR~5, the sensitivity of the worked example, all 60 runs ended after a single 30-s experiment with 40~ms of mixing or less, on 4.12~ppm in 35 runs and on 1.66~ppm in 25; the two lie at the edge of the 2\% window of the tie-break, so the random numbers of the EIG decide between them (Sec.~\ref{sec:trust}). The result does not depend on which structure is the true one: with propyl propanoate as the sample and the full scan menu, 20 of 20 runs were right at SNR~2 (median 0.40~min) and 20 of 20 at SNR~0.3 (median 8.1~min); for the acetates at SNR~2, also with the full menu, a single 12-s experiment sufficed in all 20 runs. The samples in this section use the couplings of the case file, which differ slightly from the predicted means, and otherwise the same model as the predictions.

\section{Taxane-004}
\label{sec:taxane}

ChefNMR2 returned the 7-acetate and the 5-acetate at 3:1. Only 19 of its 100 samples were valid structures for this large molecule, so these votes are themselves uncertain. The \h{} assignment was taken as known. Table~\ref{tab:stress} compares the two-stage protocol with a loop that uses TOCSY alone and trusts the predicted couplings. The predictions are the same in all rows, and only the simulated samples change. The two protons of a CH$_2$ group, and the two methyls of a C(CH$_3$)$_2$ group, must carry the same names in every 3D model before distances and couplings are averaged. An earlier version named them by their order in the file, which differs between models, and so mixed them in some groups. The names are now set by geometry, and all numbers in this section are from runs with the corrected names. The largest change is at SNR 30, where the share of right structures fell from 64 to 56\%.

\begin{table}[h]
\caption{\label{tab:stress}Stress test of taxane-004: 200 simulated samples per row, 50 for each of four candidates. Entries are right/wrong/undecided, with the median time in minutes.}
\begin{ruledtabular}
\begin{tabular}{llcccc}
SNR & Simulated sample & TOCSY only & min & TOCSY then NOESY & min\\
\colrule
1000 & as predicted & 200/0/0 & 0.5 & 191/0/9 & 0.7\\
 & vicinal couplings wrong by about 3 Hz & 169/31/0 & 0.5 & 188/0/12 & 0.7\\
 & another predicted conformer & 189/11/0 & 0.5 & 191/0/9 & 0.7\\
 & distance errors and $\tau_c$ doubled & 199/1/0 & 0.5 & 179/2/19 & 0.7\\
 & ring C in its other form & 10/189/1 & 0.5 & 181/0/19 & 0.7\\
\colrule
100 & as predicted & 196/2/2 & 0.5 & 177/0/23 & 2.4\\
 & vicinal couplings wrong by about 3 Hz & 169/31/0 & 0.5 & 174/5/21 & 2.0\\
 & another predicted conformer & 185/15/0 & 0.5 & 177/1/22 & 2.0\\
 & distance errors and $\tau_c$ doubled & 199/1/0 & 0.5 & 148/2/50 & 3.2\\
 & ring C in its other form & 0/200/0 & 0.5 & 149/3/48 & 4.0\\
\colrule
30 & as predicted & 196/4/0 & 0.7 & 112/2/86 & 17.6\\
 & vicinal couplings wrong by about 3 Hz & 157/43/0 & 0.7 & 113/0/87 & 16.4\\
 & another predicted conformer & 179/20/1 & 0.7 & 112/1/87 & 13.7\\
 & distance errors and $\tau_c$ doubled & 198/1/1 & 0.7 & 100/2/98 & 16.3\\
 & ring C in its other form & 3/195/2 & 0.7 & 85/1/114 & 24.4\\
\end{tabular}
\end{ruledtabular}
\end{table}

A flipped ring~C is the hardest test. Without other ring shapes in the predictions, the two-stage protocol was wrong in 72 of 185 decisions at SNR 1000. With them, it was wrong in 0 of 181. The flipped shapes used for the samples belong to the set added to the predictions, so this is a best case. They lie 17--33~kJ/mol above the best conformer.

If all experiment types compete from the start, the loop is faster but depends more on predicted couplings (Table~\ref{tab:mixed}). In the stressed samples the errors of couplings and distances and the correlation time are doubled. A second opinion helps: starting again from equal odds with only the types not yet used contradicted three of the four wrong decisions at SNR 1000 (one normal, two of three stressed) and wrongly contradicted 2 of 76 right ones. It confirmed the fourth wrong decision, so it reduces such errors and does not exclude them. The two rows for selective HSQC and HMBC alone describe our implementation of those experiments and not the experiments themselves: they use a single fixed $t_1$ (Sec.~\ref{sec:models}) and were ranked by the estimator whose limits Sec.~\ref{sec:trust} sets out, so a better version of either would do better than the table shows.

\begin{table}[h]
\caption{\label{tab:mixed}Taxane-004 with mixed menus, 40 simulated samples per row. The selective HSQC and HMBC rows use a single fixed $t_1$, as in Sec.~\ref{sec:models}.}
\begin{ruledtabular}
\begin{tabular}{llccc}
Menu & SNR & Decided & Right among decided & Median time (min)\\
\colrule
All types & 1000 & 40 & 39 & 0.4\\
TOCSY only & 1000 & 40 & 39 & 0.4\\
NOESY only & 1000 & 39 & 39 & 0.4\\
HSQC and HMBC only & 1000 & 40 & 40 & 0.7\\
All types, stressed & 1000 & 40 & 37 & 0.4\\
NOESY only, stressed & 1000 & 28 & 26 & 0.8\\
HSQC and HMBC only, stressed & 1000 & 40 & 40 & 0.7\\
All types & 30 & 40 & 38 & 0.7\\
NOESY only & 30 & 28 & 28 & 22\\
HSQC and HMBC only & 30 & 4 & 4 & 40\\
\end{tabular}
\end{ruledtabular}
\end{table}

\section{Ten ambiguous ChefNMR2 cases}
\label{sec:ten}

\textbf{Selection.} The ChefNMR2 repository~\cite{chefnmr2repo} contains test spectra but no ranked candidates, so we ran the public checkpoints ourselves~\cite{xiong2026chefnmr2}. The pool consisted of 270 molecules from its experimental sets NMRexp, NMRShiftDB2, and SpecTeach with 24--62 atoms, at least 30\% sp$^3$ carbon, and at least seven \h{} signals. In random order, with four molecules already known to be ambiguous placed first, 67 were screened with 12 ChefNMR2 samples each. The 17 for which the top candidate had less than 75\% of the votes and the reported structure appeared in the list were run again with 100 samples. We kept those in which the runner-up had at least one fifth of the winner's votes and the reported structure was still proposed. Exactly ten passed (Table~\ref{tab:votes}). Hypotheses are the constitutions with at least 5\% of the votes, and always the reported one, each with up to four stereoisomers that share its votes equally. Always including the reported structure uses knowledge that a real user does not have.

\textbf{How often such a loop could help.} The screen also shows how often the loop has anything to correct. Counting constitutions with stereochemistry removed, the reported structure was the top ChefNMR2 candidate in 44 of the 67 screened molecules, further down the list in 6, and absent from the list in 17 (Table~\ref{tab:screen}). Taking the 100-sample ranking for the 17 molecules that were run again, and the 12-sample screen for the other 50, the counts are 44, 5, and 18; the one molecule that moves is NMRShiftDB2-300, listed in the screen and not in the longer run. The loop can only act where the right structure is among the candidates, so the 5 or 6 molecules in the middle row are the ones it could rescue: at best it raises the share whose top structure is the reported one from 44 of 67 (66\%) to 49 or 50 of 67 (73 or 75\%). Where the candidates are genuinely tied, the gain is much larger: in the ten cases of Table~\ref{tab:votes} the reported structure had the most votes in five, and the loop chose it in 91.4\% of the samples of the reported structure at SNR 100 with the \h{} assignment known. Three caveats: the 67 are not a random sample, since four molecules already known to be ambiguous were placed first; most of them have only 12 samples, so their rankings are noisy, and the longer runs move one molecule out of 17; and the counts rest on the reported structures being correct. Section~\ref{sec:none} uses the 17 of the 12-sample screen, not the 18, for the starting probability of ``none of these''.

\begin{table}[h]
\caption{\label{tab:screen}Where the reported structure stands in the ChefNMR2 list, for the 67 screened molecules. Left: the 12-sample screen. Right: the 100-sample ranking for the 17 molecules that were run again, the 12-sample screen for the rest.}
\begin{ruledtabular}
\begin{tabular}{lcc}
Reported structure & 12 samples & with the re-runs\\
\colrule
Top candidate & 44 & 44\\
Listed, not first & 6 & 5\\
Not listed & 17 & 18\\
\colrule
Ranks below the top & 2, 2, 2, 3, 3, 5 & 2, 2, 3, 3, 6
\end{tabular}
\end{ruledtabular}
\end{table}

\begin{table}[h]
\caption{\label{tab:votes}The ten cases. Votes for the constitutions kept, with the reported one in bold; number of valid ChefNMR2 samples (of 100); rank of the reported structure; number of structures including stereoisomers; simulated samples per condition (50 per constitution).}
\begin{ruledtabular}
\begin{tabular}{llccccc}
Case & Compound type & Votes & Valid & Rank & Structures & Samples\\
\colrule
\input{tables/votes}
\end{tabular}
\end{ruledtabular}
\end{table}

\textbf{Spectra in Figs.~\ref{fig:first}--\ref{fig:last}.} The spectra are drawn at full resolution (600~MHz, line width 1.5~Hz, zero-filled eight times). The sample carries the noise of the run shown (SNR 1000, two scans); the predictions have none. Each window is one integrated region, and the shaded windows are those where the candidates differ most. The excited multiplet is reduced by the factor given above it; otherwise each panel has one vertical scale. Multiplet shapes differ between the rows because each row has its own draw of shifts and couplings. The loop compares the integrals, not the shapes.

\begin{figure}[t]
\includegraphics[width=\textwidth]{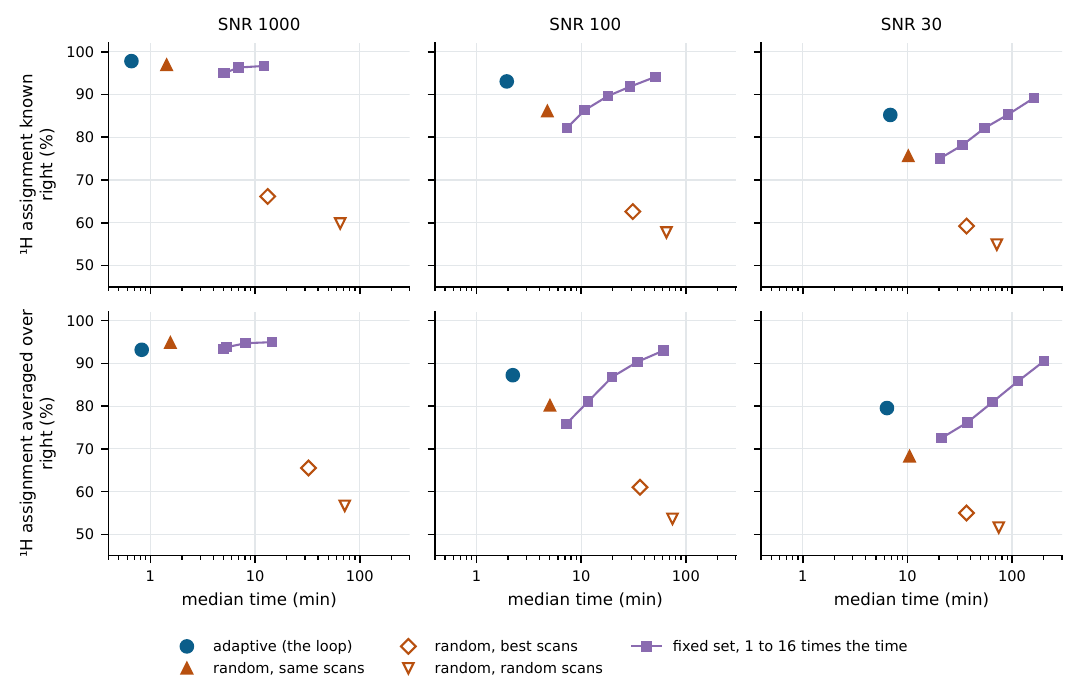}
\caption{\label{fig:choice}Share of samples with the right constitution against the median spectrometer time, mean of the ten cases, for different ways to choose the experiments (Table~\ref{tab:policy}). Filled triangles: random experiments with the scan numbers typical of the loop, the fair random comparison, added after the first results were seen. Squares: the fixed set at 1, 2, 4, 8, and 16 times the mean time of the loop, but at least two scans per experiment. The loop is the fastest choice in every panel; longer fixed sets can exceed its share of right decisions.}
\end{figure}

\textbf{Proton names.} The mixed proton names described in Sec.~\ref{sec:taxane} also affected nine of the ten cases, all but SpecTeach-190. The main runs, the stress test, the comparison of ways to choose experiments, the test of more ring shapes, the runs with the right structure missing, the replay of the ranking, and the test of convergence (Sec.~\ref{sec:trust}) were therefore repeated with the corrected names and the same settings and random seeds. The 3D models are also the same, except for NMRShiftDB2-257, where the correction changed which near-duplicate shapes the selection keeps. These runs are the source of Figs.~3 to 5 of the main text, Tables~\ref{tab:outcomes}, \ref{tab:stereo}, \ref{tab:stressten}, \ref{tab:stresstenst}, \ref{tab:policy}, \ref{tab:shapes}, \ref{tab:assign}, and \ref{tab:none}--\ref{tab:user}, and Figs.~\ref{fig:choice}, \ref{fig:first}--\ref{fig:last}, and~\ref{fig:calibration}. The tests with relaxation (Secs.~\ref{sec:models} and~\ref{sec:limits}) were repeated with the corrected names as well. The mean shares of the loop changed by at most 1.2 points for the constitution and 1.7 points for the full structure.

\textbf{Outcomes.} Tables~\ref{tab:outcomes} and~\ref{tab:stereo} give the results for each case, and Figs.~\ref{fig:first}--\ref{fig:last} show candidates, spectra, a typical run, and the efficiency. Samples are drawn in equal numbers from all constitutions. For samples of the reported structure only (50 per case), the means were 97.4\% right and 0\% wrong at SNR 1000, 91.4\% and 0.2\% at 100, and 80.0\% and 0\% at 30.

\begin{table}[h]
\setlength{\tabcolsep}{2pt}\caption{\label{tab:outcomes}Constitution: right/wrong/undecided in \% of the simulated samples, \h{} assignment known. Table~\ref{tab:assign} gives the results for uncertain assignments.}
\begin{ruledtabular}
\begin{tabular}{lccc}
Case & SNR 1000 & SNR 100 & SNR 30\\
\colrule
\input{tables/outcomes}
\end{tabular}
\end{ruledtabular}
\end{table}

\begin{table}[h]
\caption{\label{tab:stereo}Full structure including relative configuration: right/wrong in \% of the simulated samples (the rest is undecided), and median time in minutes until the end of the run, undecided runs included.}
\begin{ruledtabular}
\begin{tabular}{lcccccccc}
 & \multicolumn{2}{c}{SNR 1000} & \multicolumn{2}{c}{SNR 100} & \multicolumn{2}{c}{SNR 30} & \multicolumn{2}{c}{averaged, SNR 100}\\
Case & \% & min & \% & min & \% & min & \% & min\\
\colrule
\input{tables/stereo}
\end{tabular}
\end{ruledtabular}
\end{table}

\textbf{Stress test.} The simulated samples were given errors that the predictions do not share (Tables~\ref{tab:stressten} and~\ref{tab:stresstenst}). The rules were fixed before the runs. After the first case we added one row, marked in the tables, because errors of 3~Hz in \emph{all} vicinal couplings are larger than real ones for methyl and aromatic couplings. In the added row only the couplings that vary by several hertz from molecule to molecule are wrong. Most wrong decisions of the original row come from NMRexp-480 (23\% wrong at SNR 1000), which is decided by its aromatic couplings. In the ``shape'' rows the molecule sits in one shape 12--60~kJ/mol above the best, or in any other shape than the best where there is none in that range. Such shapes carry a quarter of the weight in the predictions. For ``not in the predictions'', every second one was removed from the predictions of all candidates and only the removed ones were used for samples. This is the main risk for the configuration.

\begin{table}[h]
\caption{\label{tab:stressten}Stress test of the ten cases, constitution: right/wrong/undecided in \%, mean of the ten cases, 1,650 samples per entry. $^{\rm a}$Row added after the first results were seen.}
\begin{ruledtabular}
\begin{tabular}{lcccc}
 & \multicolumn{3}{c}{\h{} assignment known} & averaged\\
Simulated sample & SNR 1000 & SNR 100 & SNR 30 & SNR 100\\
\colrule
\input{tables/stress_ten}
\end{tabular}
\end{ruledtabular}
\end{table}

\begin{table}[h]
\caption{\label{tab:stresstenst}The same runs, full structure including relative configuration: right/wrong in \%. $^{\rm a}$As in Table~\ref{tab:stressten}.}
\begin{ruledtabular}
\begin{tabular}{lcccc}
 & \multicolumn{3}{c}{\h{} assignment known} & averaged\\
Simulated sample & SNR 1000 & SNR 100 & SNR 30 & SNR 100\\
\colrule
\input{tables/stress_ten_stereo}
\end{tabular}
\end{ruledtabular}
\end{table}

\textbf{Adaptive, random, and fixed choice.} The same samples were analyzed with experiments chosen in other ways, with the same update and the same rules for stopping (Table~\ref{tab:policy}, Fig.~\ref{fig:choice}). Two random rows were planned: a random experiment with its best number of scans, and a random experiment with a random number of scans, as in Table~\ref{tab:random}. Both do badly, mostly because they spend hours on long scans that no spectroscopist would choose. After the first four cases we therefore added a fairer row: a random experiment with the median number of scans that the loop used for that kind of experiment, case, and SNR. This is the comparison quoted in the main text. The fixed set has one TOCSY (80~ms) and one NOESY (400~ms) on every signal of the menu, with equal scans, analyzed together. Its total time is a multiple of the mean time of the loop, but at least two scans per experiment, or about 5~min.

With known assignments the fixed set reaches the share of right decisions of the loop at 8 to 16 times its time for SNR 100 and at about 8 times for SNR 30. With averaged assignments, about 4 times is enough, although with more wrong decisions at SNR 30 (2.1\% against 0.5\% at four times the time; at SNR 100 the difference, 1.8\% against 1.5\%, is not clear). At SNR 1000 the shortest fixed set does about as well as the loop, and the loop only saves time, 0.8 instead of 5~min. The fairer random choice also reaches a similar share there, but with averaged assignments it is wrong in 4.5\% of samples instead of 1.6\%.

\begin{table}[h]
\setlength{\tabcolsep}{2pt}\caption{\label{tab:policy}Choice of experiments: right/wrong/undecided in \% for the constitution, mean of the ten cases, and median time in minutes (geometric mean over the cases, undecided runs included). $^{\rm a}$Row added after the first results were seen.}
\begin{ruledtabular}
\begin{tabular}{lcccccc}
 & \multicolumn{2}{c}{SNR 1000} & \multicolumn{2}{c}{SNR 100} & \multicolumn{2}{c}{SNR 30}\\
Choice & \% & min & \% & min & \% & min\\
\colrule
\multicolumn{7}{l}{\emph{\h{} assignment known}}\\
\input{tables/policy_known}\\
\colrule
\multicolumn{7}{l}{\emph{\h{} assignment averaged over}}\\
\input{tables/policy_averaged}
\end{tabular}
\end{ruledtabular}
\end{table}

\textbf{More ring shapes.} The weak point above was tested further (Table~\ref{tab:shapes}). The NOESY predictions of every candidate were widened in two steps: all force-field minima below 60~kJ/mol found from 240 starts instead of 40, and then 80 distorted shapes between minima, made by pulling or pushing two random atom pairs by up to 25\%. The number of draws per candidate was raised from 1,600 to 4,000, and the rules, samples, and seeds were otherwise those of the stress test. The criterion for success, fixed before the runs, was that wrong configurations in the samples whose true shape is absent should fall to half or less at SNR 1000 and 100, and that right configurations in samples as predicted should fall by less than 5 points.

Wrong configurations fell from 9.3 to 3.4\% at SNR 1000 and from 6.7 to 4.0\% at SNR 100. The criterion was therefore met at SNR 1000 and missed at SNR 100. Part of the gain is not due to the shapes at all: with the old shapes and 4,000 draws the figures are already 8.1 and 6.8\%. Against that row the wider shapes lower the wrong share by 4.7 points at SNR 1000 (95\% interval 0.7 to 9.3) and 2.7 at SNR 100 (0.4 to 5.5); with averaged assignments the change, 1.0 points, is not significant. The price is that fewer samples are decided when the shapes are as predicted, 76.3 instead of 80.6\% right at SNR 100 and 64.3 instead of 67.8\% with averaged assignments. For samples whose true shape came from another force field, wrong configurations fell from 7.1 to 3.7\% at SNR 1000 and from 5.2 to 3.2\% at SNR 100. When no predicted shape lies within 1~{\AA} of the true one, 7.1\% are still wrong at SNR 1000, against about 1\% when one does, and NMRShiftDB2-247, whose candidates have only four to eight minima each, stays the worst case at 11.0\% of the samples whose true shape is absent, followed by NMRShiftDB2-204 at 10.0\%. A verdict of 0.99 on the configuration is thus still wrong more often than 1\% of the time when the ring shape is badly predicted.

\begin{table}[h]
\caption{\label{tab:shapes}Ring shapes in the NOESY predictions: full structure including relative configuration, right/wrong in \% of the simulated samples, mean of the ten cases. The held-out shapes lie 12--60~kJ/mol above the best one and each sample sits in a single shape, so these samples are harder than usual.}
\begin{ruledtabular}
\begin{tabular}{lccc}
 & \multicolumn{2}{c}{\h{} assignment known} & averaged\\
Shapes in the predictions & SNR 1000 & SNR 100 & SNR 100\\
\colrule
\multicolumn{4}{l}{\emph{True shape removed from the predictions}}\\
\input{tables/shapes_removed}\\
\colrule
\multicolumn{4}{l}{\emph{Shapes as predicted (the price)}}\\
\input{tables/shapes_aspredicted}
\end{tabular}
\end{ruledtabular}
\end{table}

\section{Assignment of the \h{} signals}
\label{sec:assign}

Shifts were predicted by gradient-boosted trees that see the atom types within five bonds, ring sizes, and substituent patterns around each carbon. The training data come from nmrshiftdb2~\cite{kuhn2015}, without any molecule of the ChefNMR2 test sets. The mean absolute error was 0.21~ppm. The most probable assignment was right for 64\% of the proton groups, but for all groups in only 15 of 103 test molecules. For each candidate we therefore drew 40 plausible assignments by repeating the matching with predicted shifts perturbed by their expected errors, so that likely assignments occur more often. In the ``averaged'' mode the particles are spread over these 40 draws. This mode needed more particles: with 1,000 TOCSY draws per constitution it produced overconfident wrong decisions for NMRShiftDB2-064, and we used 4,000. In our simulations the right assignment was always among the 40. For a real sample it can be missing.

Table~\ref{tab:assign} compares the two treatments. In both, the sample follows another plausible assignment. If the predictions ignore this, about a third of the decisions are wrong at every SNR: more signal does not cure a wrong assignment.

\begin{table}[h]
\setlength{\tabcolsep}{1pt}\caption{\label{tab:assign}Uncertain \h{} assignment, constitution: right/wrong/undecided in \% of the simulated samples, when the predictions ignore the uncertainty or average over 40 plausible assignments.}
\begin{ruledtabular}\footnotesize
\begin{tabular}{lcccccc}
 & \multicolumn{3}{c}{ignored} & \multicolumn{3}{c}{averaged}\\
Case & SNR 1000 & SNR 100 & SNR 30 & SNR 1000 & SNR 100 & SNR 30\\
\colrule
\input{tables/assignment}
\end{tabular}
\end{ruledtabular}
\end{table}

\section{Tests of the update on measured spectra}
\label{sec:real}

Both data sets belong to the SpecDeck study~\cite{runcie2026specdeck,zenododata}. The paper had been read before the analysis, so neither test is blind. No selective 1D spectra exist for these samples, so the tests concern the update only.

\begin{figure}[h]
\includegraphics[width=\textwidth]{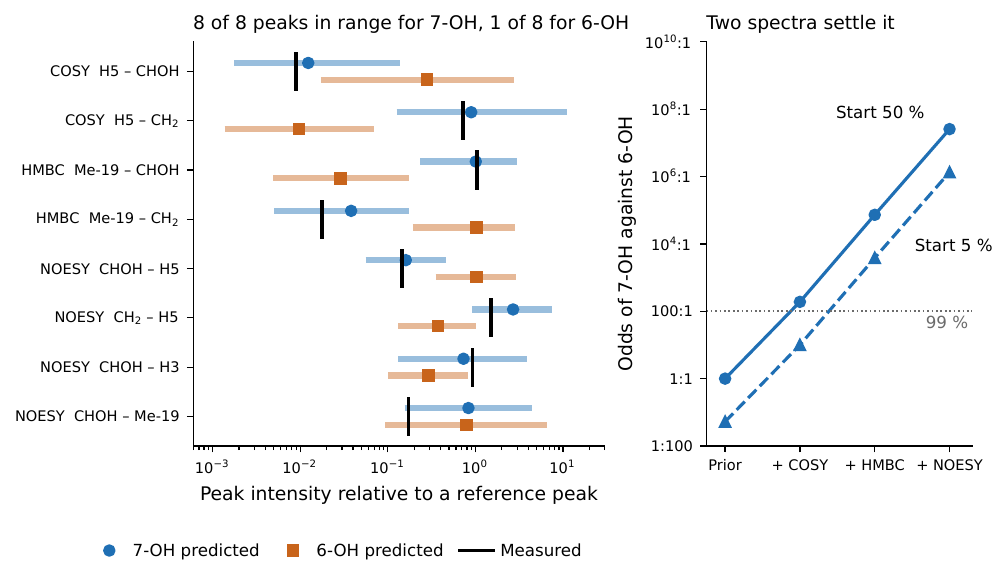}\\[6pt] \includegraphics[width=0.85\textwidth]{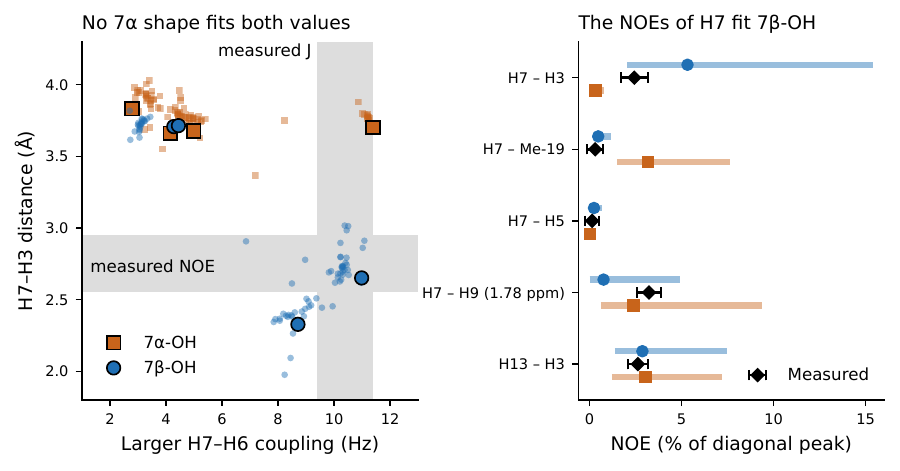}
\caption{\label{fig:j053}J-053, measured data. Left: measured peak ratios (black) and predicted medians with 90\% ranges for 7-OH (blue) and 6-OH (orange). Right: odds after each spectrum, starting from 50\% and from 5\%. Both redrawn with the corrected inputs. Below, configuration at C7. Left: larger H7--H6 coupling and H7--H3 distance for all modeled ring shapes of the $7\alpha$ and $7\beta$ alcohols (large symbols, GFN2-xTB conformers; small symbols, wider set); gray, measured coupling $\pm1$~Hz and the distance that the H7--H3 NOE implies relative to H13--H3. Right: measured NOEs (black, with errors) and predicted medians with 90\% ranges.}
\end{figure}

\textbf{Taxane J-053} (500~MHz, CDCl$_3$). A thesis assigned a 6-hydroxyl group, and SpecDeck revised this to 7-hydroxyl. We compared logarithmic ratios of eight cross peaks in the COSY, HMBC, and NOESY spectra with predictions for both epimers of each candidate (Fig.~\ref{fig:j053}). The COSY model uses Spynach operators with the actual acquisition and processing parameters; HMBC and NOESY use analytic expressions. A 5\% probability that any peak, and any whole spectrum, is misleading keeps the odds moderate. The allowance for a whole spectrum was added after we had seen the first result, and it lowers the odds.

\begin{table}[h]
\caption{\label{tab:j053}J-053: cumulative evidence for 7-OH against 6-OH. Lower part: probability of each configuration, from equal starting probabilities, by couplings, by NOEs, and by both.}
\begin{ruledtabular}
\begin{tabular}{lccc}
After & ln (Bayes factor) & $p$(7-OH), start 0.5 & $p$(7-OH), start 0.05\\
\colrule
COSY & 5.2 & 0.995 & 0.909\\
+ HMBC & 11.2 & $>0.9999$ & 0.9997\\
+ NOESY & 17.1 & $>0.9999$ & $>0.9999$\\
\end{tabular}
\end{ruledtabular}
\\[6pt]
\begin{ruledtabular}
\begin{tabular}{llcccc}
Ring shapes & Evidence & $7\beta$ & $7\alpha$ & 6-OH (both) & ln (Bayes factor), $\beta$ to $\alpha$\\
\colrule
Conformers & couplings & 0.911 & 0.028 & 0.061 & 3.5\\
 & NOEs & 0.994 & 0.006 & $<0.001$ & 5.1\\
 & both & 0.9999 & 0.0001 & $<0.0001$ & 9.3\\
Wider set & couplings & 0.820 & 0.130 & 0.050 & 1.8\\
 & NOEs & 0.991 & 0.008 & 0.002 & 4.9\\
 & both & 0.9998 & 0.0001 & $<0.0001$ & 8.9
\end{tabular}
\end{ruledtabular}
\end{table}

All eight ratios lie within the 90\% ranges predicted for 7-OH, and one of the eight within those for 6-OH. Two planned NOESY peaks could not be used because of baseline artifacts. Two inputs were corrected after the first analysis. The volume of the CHOH--H3 peak had been overestimated, 2.4 instead of 0.9 times the reference peak, because its baseline was taken on the CHOH diagonal peak 0.12~ppm away; all amplitudes are now fitted along $t_1$ at the known shifts. The two protons of a CH$_2$ group had also been interchanged between conformers when their couplings were averaged. The corrections change the cumulative ln (Bayes factor) from 5.2, 11.2, and 19.4 to 5.2, 11.2, and 17.1.

\textbf{Configuration of J-053 at C7.} We compared four candidates with equal starting probabilities, the $7\beta$ and $7\alpha$ alcohols and both 6-OH epimers, using two kinds of evidence. The first is the multiplet of the CHOH proton, fitted together with the diethyl ether quartet in both \h{} spectra (10.4, 5.4, and 4.1~Hz, equal within 0.15~Hz in the two spectra) and compared with couplings from the Haasnoot equation. The second is fourteen NOE amplitudes relative to the diagonal, compared with a full relaxation-matrix model, which includes spin diffusion. The geometries are conformers optimized with GFN2-xTB, with an energy uncertainty of 1~kcal/mol. We allowed a 5\% probability that any value, and either kind of evidence as a whole, is misleading. The lower part of Table~\ref{tab:j053} gives the result for these conformers and for a wider set of ring shapes: all minima of a longer search (25\% of the weight) and 80 distorted shapes per candidate (25\%).

Some $7\alpha$ ring shapes do have an H7--H6 coupling above 8~Hz, the lowest 5.7~kcal/mol above the best $7\alpha$ conformer, but in all of them H7 is at least 3.7~\AA{} from H3 (Fig.~\ref{fig:j053}, below). The measured H7--H3 NOE is as strong as the H13--H3 NOE, whose distance is 2.7~\AA{} in the models, and the NOE from H7 to methyl~19, which $7\alpha$ predicts to be the stronger one, is below the noise. The ether signal does not contribute: the H7--H3 amplitude is the same in three slices of the H7 multiplet that are free of ether. Without the H7--H3 peak the probability of $7\beta$ is still 0.998. This test was not blind either: the arguments of SpecDeck were known, and the wider set of shapes was added after the first result. It assumes the relative configuration at C1, C3, C8, and C13.

\begin{figure}[h]
\makebox[\textwidth][c]{\includegraphics[width=7.2in]{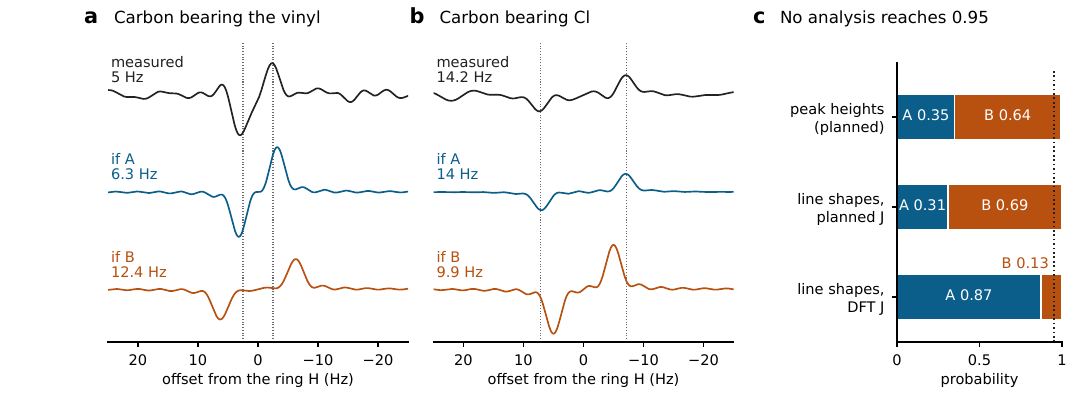}}
\caption{\label{fig:ajk}AJK-070, measured data. (a, b) HMBC traces of the ring proton at the two substituted ring carbons (black) and predictions for candidates A (blue) and B (orange), all on one vertical scale. The numbers are the C--H couplings; dotted lines mark the measured one. (c) Probabilities in three analyses; only the first was planned.}
\end{figure}

\begin{figure}[p]
\makebox[\textwidth][c]{\includegraphics[width=7in]{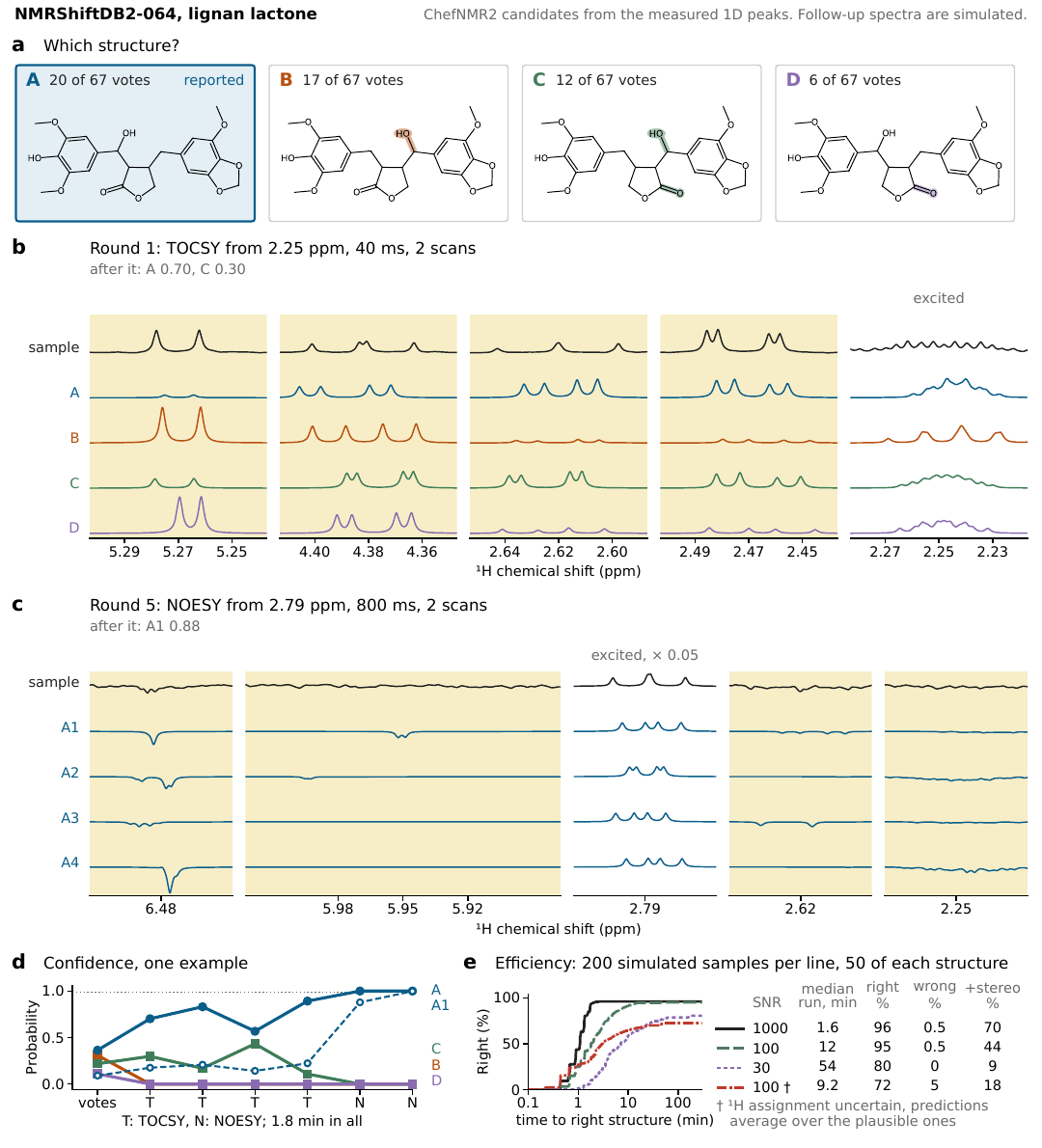}}
\caption{\label{fig:first}NMRShiftDB2-064, lignan lactone. (a) Candidates and ChefNMR2 votes; the reported structure has a blue background. (b, c) Two of the simulated selective spectra: the sample with the noise of the run, and one typical noise-free prediction per candidate. (d) Probabilities in one typical run at SNR 1000; dashed lines are single stereoisomers. (e) Share of simulated samples with the right constitution against spectrometer time, and summary values.}
\end{figure}

\textbf{Chloropyrimidine AJK-070} (600~MHz, CDCl$_3$). Candidate A is the accepted 2-chloro-4-vinyl-5-acryloylpyrimidine and B the 4-chloro-2-vinyl isomer. A third hypothesis, N, stands for ``none of these'': the ten other regioisomers and an unstructured alternative with any coupling between 0 and 16~Hz. Starting probabilities were 0.45, 0.45, and 0.10. The planned analysis of the measured HMBC peak heights gave 0.35, 0.64, and 0.009, which is undecided and leans toward the wrong isomer. SpecDeck's agent also assigned the wrong isomer from these spectra, while stating that its evidence was weak; the accepted structure rests on the connectivity of a downstream cycloaddition product. Two further analyses were added after we had seen the spectra. Fits of the line shapes gave 0.31, 0.69, and 0.002 with the planned coupling ranges, and 0.87, 0.13, and 0.0004 with ring couplings from density-functional theory (Fig.~\ref{fig:ajk}). None reached 0.95. The peak expected to decide, from the vinyl CH to C5, is hidden by a neighboring signal and a one-bond satellite. This is only part of the explanation, because the preference also reverses with the couplings assumed for the ring.

We then asked in simulation which selective experiment would settle the matter between A and B, from equal odds and with a threshold of 0.95 (Table~\ref{tab:ajk}). TOCSY and HSQC carry no information here, because both candidates have the same spin systems. A step-by-step run at SNR 40 chose the same pair of experiments, reached 0.96, and missed its target of 0.99.

\begin{table}[h]
\caption{\label{tab:ajk}AJK-070: simulated selective experiments, right/wrong in \% of simulated cases. SNR 40 corresponds to the real sample.}
\begin{ruledtabular}
\begin{tabular}{lcccc}
 & \multicolumn{2}{c}{SNR 40} & \multicolumn{2}{c}{SNR 400}\\
Experiment & min & right/wrong & min & right/wrong\\
\colrule
HMBC on ring H (8.68 ppm) & 29 & 49/0.2 & 2 & 67/0\\
NOESY on acryloyl CH (6.78 ppm), 800 ms & 57 & 48/0.4 & -- & --\\
NOESY on vinyl CH (6.97 ppm), 1500 ms & -- & -- & 16 & 91/0.2\\
HMBC on 8.68 ppm and NOESY on 6.78 ppm & 86 & 82/0 & 6 & 95/0\\
Same pair, predictions worse than assumed & 86 & 63/4 & 6 & 79/7\\
\end{tabular}
\end{ruledtabular}
\end{table}

\section{Speed}
\label{sec:speed}

\textbf{Spynach against Spinach.} The comparison in the main text is taken from the benchmark suite in the Spynach repository~\cite{spynach}: Spinach~2.13 in MATLAB R2026b with a pool of 11 workers, and Spynach with compiled (Numba) kernels, on a 12-core Apple-silicon computer. Relative differences between the results are $3.9\times10^{-13}$ (lithium-ion exchange), $1.2\times10^{-13}$ (methylaziridine), $2.3\times10^{-12}$ (strychnine), and $8.1\times10^{-11}$ (PF$_6^-$). Three details matter. For lithium-ion exchange, Spynach ran in a Linux container on that computer. The strychnine time of Spinach includes about 17.5~s for starting the parallel pool; without it the gain is about 1.4. Without the compiled kernels Spynach is slower than Spinach for methylaziridine (1631~s against 846~s). All entries are single timings, and none of the four problems is the TOCSY or NOESY calculation that the loop uses. They are an indication of speed and not a controlled comparison.

\textbf{Block algorithm.} We timed one parameter draw of a selective TOCSY with four mixing times on one core of a 2.3-GHz Xeon processor. The general route builds the spin system, operators, and Hamiltonian in Spynach and propagates the density matrix. The block route diagonalizes the Hamiltonian in each $M_z$ block and reuses the operators. For nine spins, propagation alone takes 383~ms in the general route, so most of the gain comes from the algorithm and not from reusing operators. The largest difference between the two routes was $7\times10^{-12}$. One NOESY draw for 25 protons and three mixing times takes 0.29~ms.

\textbf{Whole library.} The ten cases with averaging over assignments needed 132,000 TOCSY and 129,600 NOESY draws. With the menu of excited signals and mixing times, this gives 3.87~million TOCSY and 3.72~million NOESY predictions. They took 1,670~s in total on four cores, 9--393~s per case. With known assignments the total was 489~s, 4--120~s per case. All decisions of one run take about 1~s on one core.

\section{Assumptions that a measurement must test}
\label{sec:limits}

\begin{enumerate}
\setlength{\itemsep}{0pt}
\item Samples and predictions come from the same family of models. The stress tests relax this only in part.
\item Selective pulses, filters, and gradients are ideal. Zero-quantum artifacts between coupled protons, which can resemble NOEs in short experiments, are not modeled.
\item Relaxation during TOCSY mixing and INEPT delays is neglected. Repeating the ten-case study with dipolar relaxation during TOCSY mixing, in both predictions and samples, changed the share of right decisions by no more than sampling error when the assignment was known. The one borderline case is SNR 100, where the runs with corrected proton names gave 1.1 points more right decisions with relaxation (95\% interval 0.1 to 2.2). It is the largest of the six differences for the constitution (three SNR, assignment known or averaged), and the other five intervals include zero. For the full structure no share moved by more than 1.3 points. For larger or more slowly tumbling molecules it must be included. Section~\ref{sec:models} gives the size of the effect for TOCSY.
\item Impurities, solvent signals, and exchange are absent. Signals of OH and NH protons are left out.
\item In all selective runs outside Sec.~\ref{sec:none}, the true structure is among the hypotheses. Section~\ref{sec:none} shows what happens when it is missing.
\item The 3D models are a random selection. Building them for four of the ten cases with a newer version of RDKit (2026.9.3 instead of 2025.9.6), which returns other conformers, moved the share of right full structures by up to 14.5 points for the flexible molecules (NMRShiftDB2-064 at SNR 30 from 7.5 to 22\%, NMRexp-110 at SNR 100 from 66.5 to 76\%), while constitutions moved by at most 7 points. The share of right configurations for one flexible molecule is therefore less certain than its sampling error suggests.
\item The model errors $\sigma_{\rm abs}$ and $\sigma_{\rm rel}$ are estimates and should be calibrated on known compounds.
\item Related experiments, such as the same excitation with another delay, are treated as having independent model errors.
\item The design looks one step ahead and may miss pairs of experiments that are useful only together.
\end{enumerate}

\section{When the right structure is missing}
\label{sec:none}

\textbf{Loop and samples.} These runs used the version of the loop that is meant for measured spectra. It reads spectra from files, averages over 40 plausible \h{} assignments and an unknown intensity scale, allows a 5\% chance that a spectrum misleads, and warns of a misfit when at most 0.5\% of simulated spectra are as unlikely as the observed one. There were 10 new samples per case. Each was run twice at SNR 1000 and twice at SNR 100: once with the right structure on the list, and once with its constitution removed before the loop started. In 13 of the 400 runs the loop excited a signal with no C--H proton; they are left out. The runs were repeated after a baseline fit in the reader for measured spectra was corrected; the numbers below are those of the repeated runs, made once more with the corrected proton names (Sec.~\ref{sec:ten}). The two SNR values use the same samples and are not independent.

\textbf{``None of these''.} This hypothesis has a starting probability of 0.25, because the reported structure was absent from the ChefNMR2 list in 17 of the 67 screened molecules. It predicts each region separately, half the weight from what all candidates together predict there and half from what they predict for any other region. It thus allows the usual intensities, but no pattern that ties regions or spectra together. It takes no part in choosing experiments. We compared four rules, fixed before the runs. Two of them add three NOESY spectra after the decision (400~ms, 32 scans, signals not yet excited by NOESY first).

\begin{table}[h]
\caption{\label{tab:none}Outcome at both SNR values together, number of runs. ``Wrong accepted'' and ``right accepted'': one constitution passes the limit without a misfit warning. ``Noticed'': misfit warning, or ``none of these'' at 0.9 or more.}
\setlength{\tabcolsep}{2pt}\begin{ruledtabular}
\begin{tabular}{lccccc}
 & \multicolumn{3}{c}{right structure missing, 153 runs} & \multicolumn{2}{c}{right structure listed, 194 runs}\\
Rule & wrong accepted & noticed & undecided & right accepted & wrong accepted\\
\colrule
A: 0.99, as in the main text & 86 (56\%) & 49 & 18 & 172 (89\%) & 3\\
B: 0.999 after three more NOESY & 48 (31\%) & 51 & 54 & 145 (75\%) & 2\\
C: 0.99 with ``none of these'' & 53 (35\%) & 55 & 45 & 159 (82\%) & 3\\
D: B and C together & 42 (27\%) & 57 & 54 & 145 (75\%) & 2
\end{tabular}
\end{ruledtabular}
\end{table}

\textbf{Result.} Table~\ref{tab:none} covers the eight cases in which at least two candidates remained after the removal. The strictest rule lowers false acceptance from 56\% to 27\% but does not remove it, and it accepts fewer right structures. With the right structure listed, both strict rules accepted a wrong one in 2 of 194 runs, both of NMRShiftDB2-064. Most of that gain comes from the stricter limit and the three extra spectra: without the ``none of these'' hypothesis the same rule gives 31\%, and the hypothesis itself reached 0.9 in only 6 of the 153 runs. The wrong candidates are mostly close relatives of the right structure and explain the spectra well; 31 of the 42 remaining errors come from NMRShiftDB2-064, NMRexp-480, and NMRexp-056. Starting probabilities of 0.10 and 0.50 gave 42 and 41 false acceptances. In the other two cases a single wrong candidate remained. Rule D accepted it in none of 40 runs, and rule B, which has nothing to compare it with, in 20.

\bibliography{refs}

\clearpage

\begin{figure}[p]
\makebox[\textwidth][c]{\includegraphics[width=7.2in]{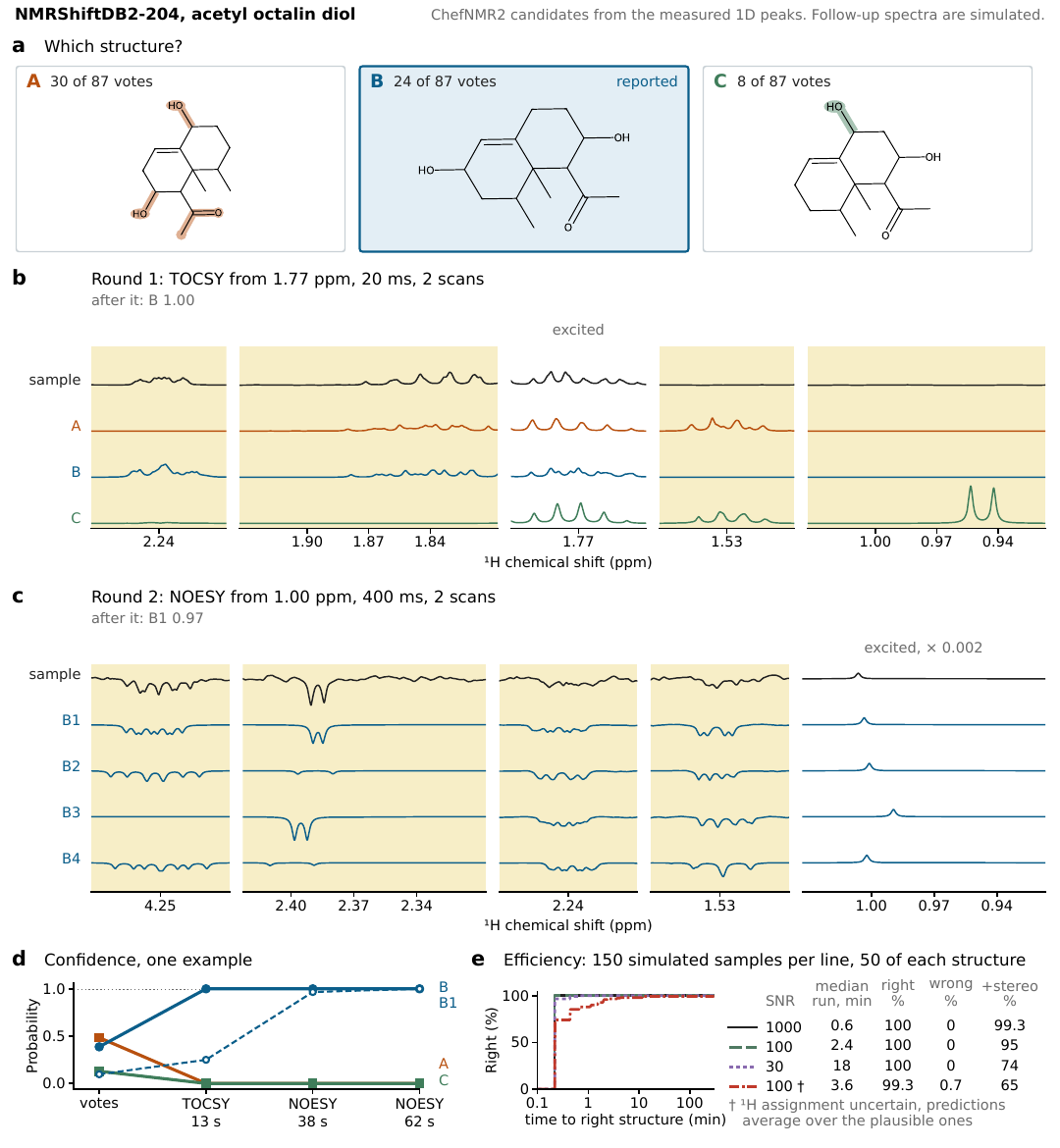}}
\caption{NMRShiftDB2-204, acetyl octalin diol. Panels as in Fig.~\ref{fig:first}.}
\end{figure}
\begin{figure}[p]
\makebox[\textwidth][c]{\includegraphics[width=7.2in]{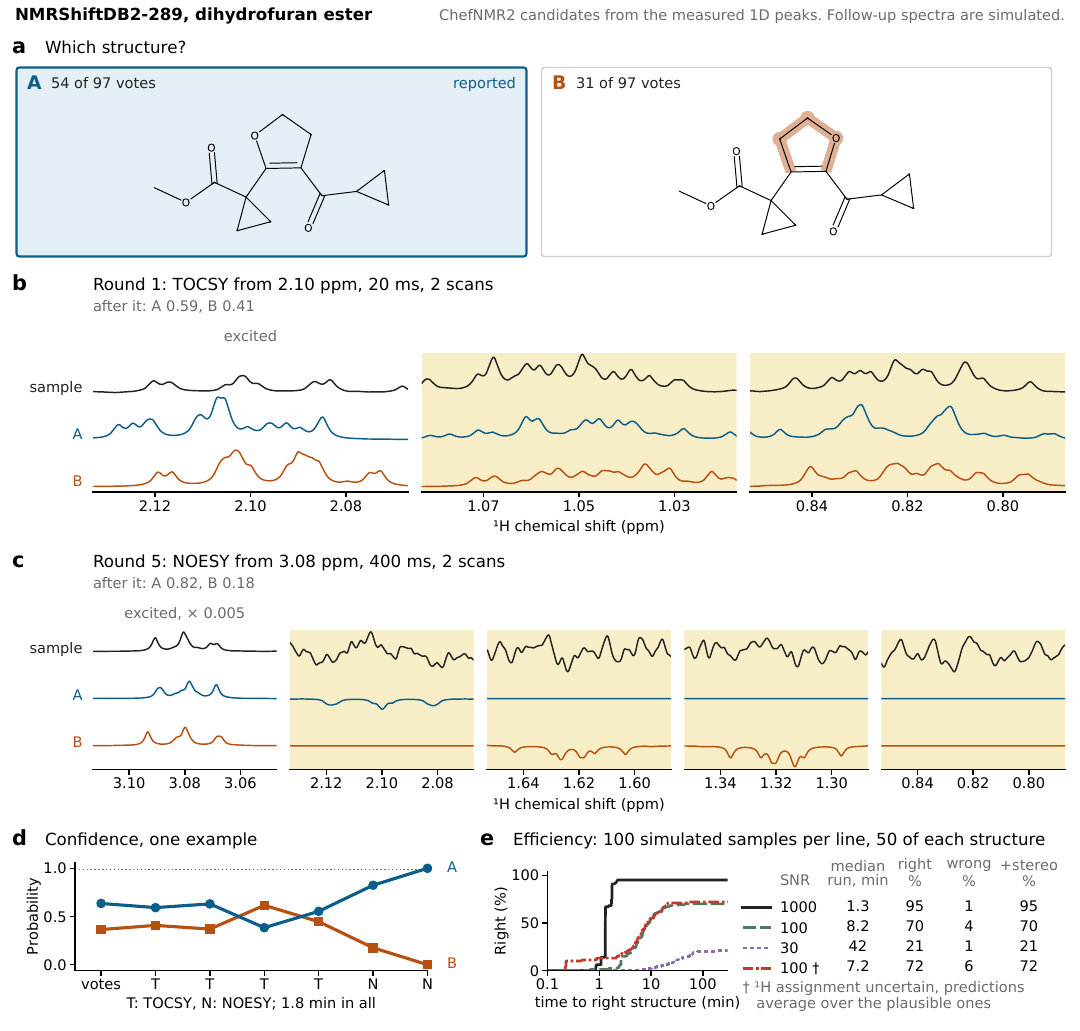}}
\caption{NMRShiftDB2-289, dihydrofuran ester. Panels as in Fig.~\ref{fig:first}.}
\end{figure}
\begin{figure}[p]
\makebox[\textwidth][c]{\includegraphics[width=7.2in]{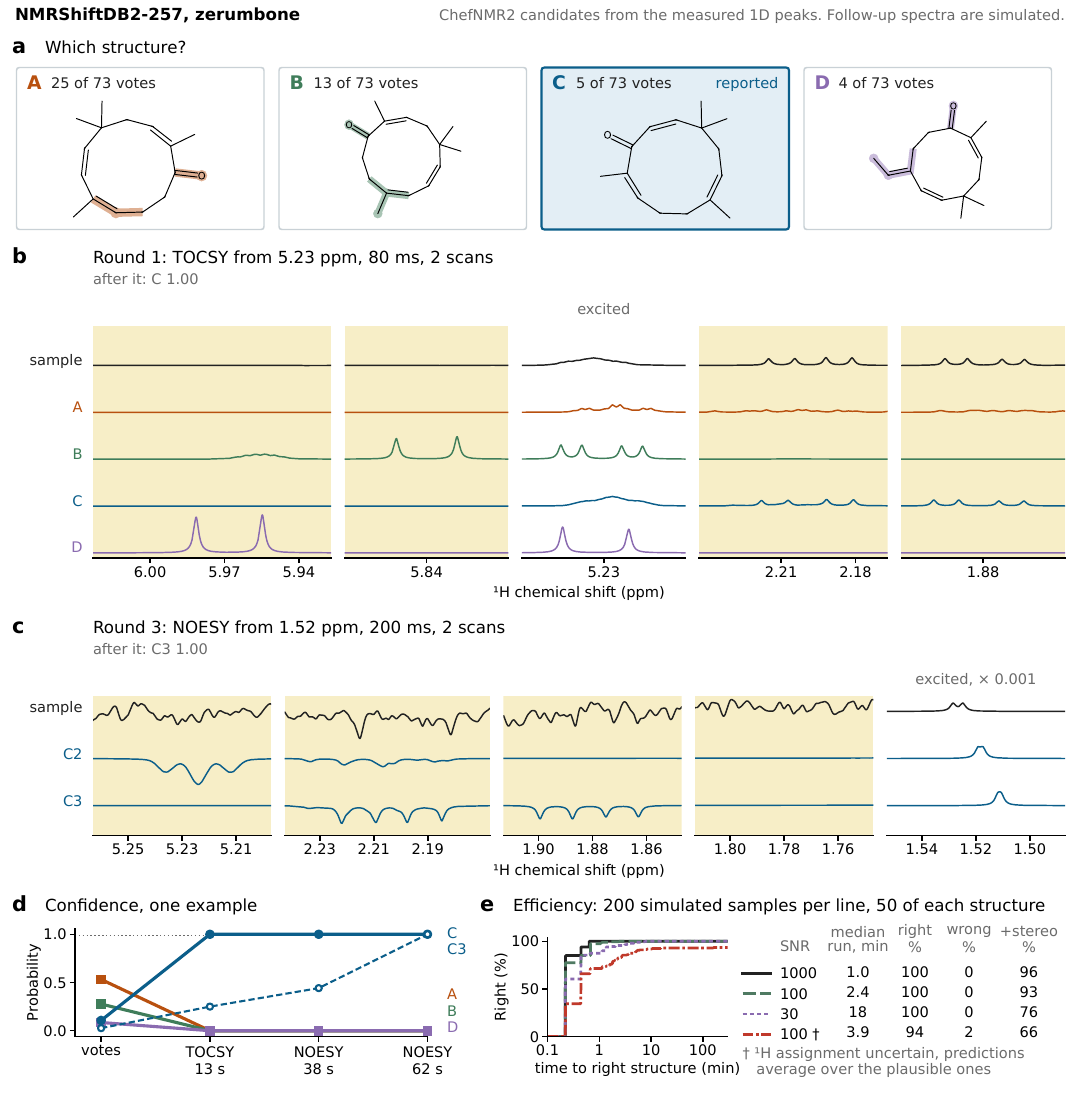}}
\caption{NMRShiftDB2-257, zerumbone. Panels as in Fig.~\ref{fig:first}.}
\end{figure}
\begin{figure}[p]
\makebox[\textwidth][c]{\includegraphics[width=7.2in]{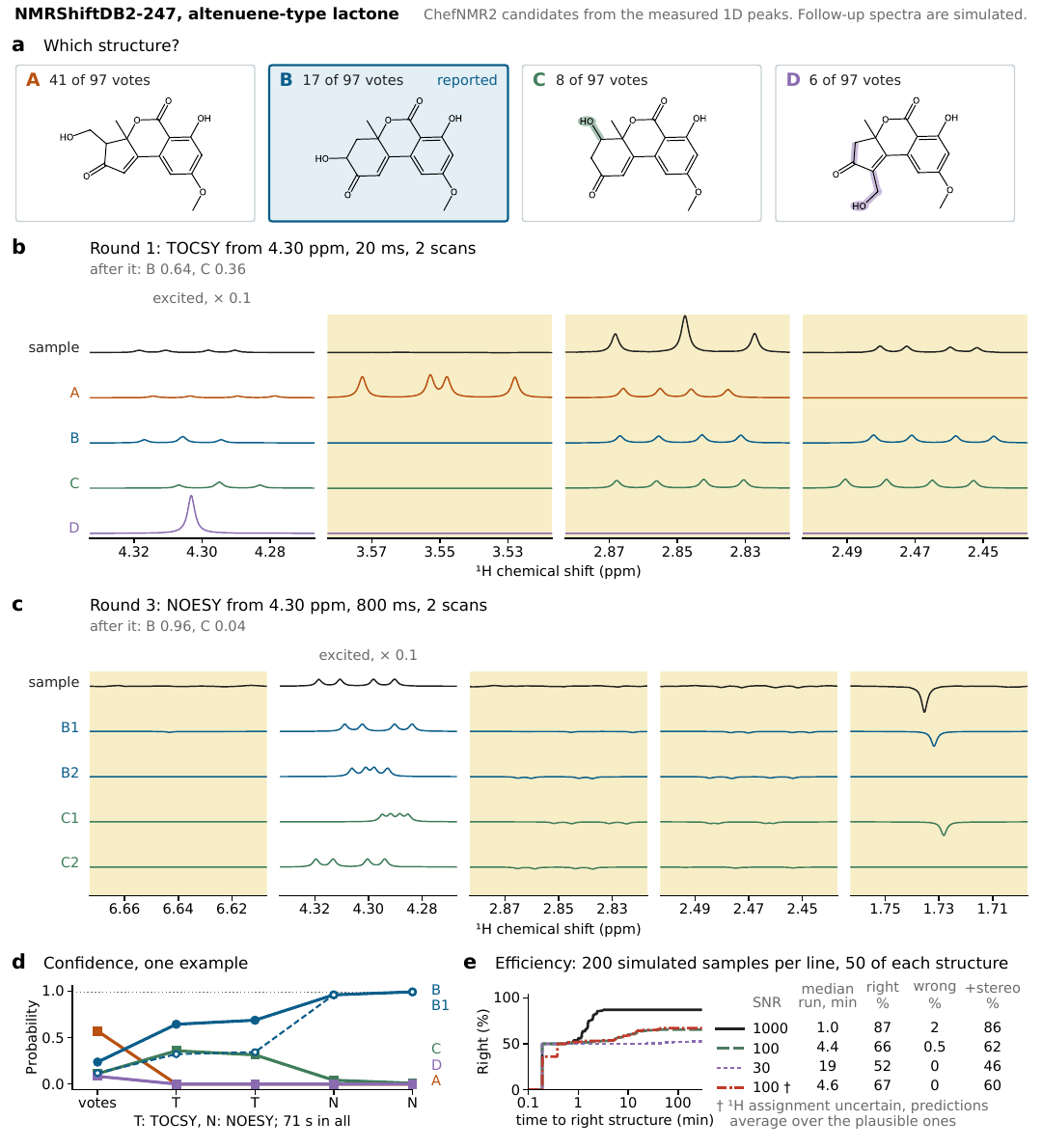}}
\caption{NMRShiftDB2-247, altenuene-type lactone. Panels as in Fig.~\ref{fig:first}.}
\end{figure}
\begin{figure}[p]
\makebox[\textwidth][c]{\includegraphics[width=7.2in]{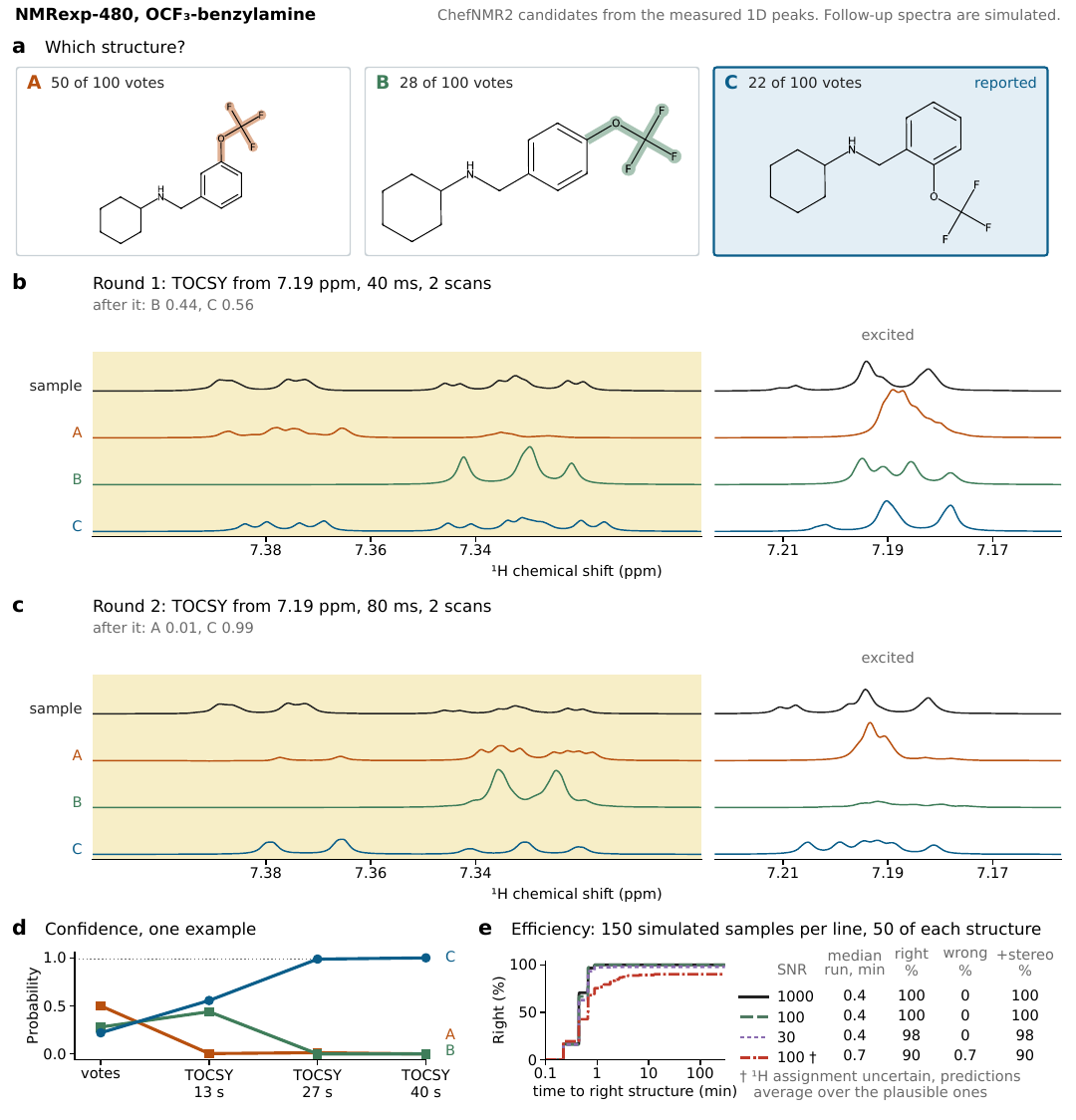}}
\caption{NMRexp-480, OCF$_3$-benzylamine. Panels as in Fig.~\ref{fig:first}.}
\end{figure}
\begin{figure}[p]
\makebox[\textwidth][c]{\includegraphics[width=7.2in]{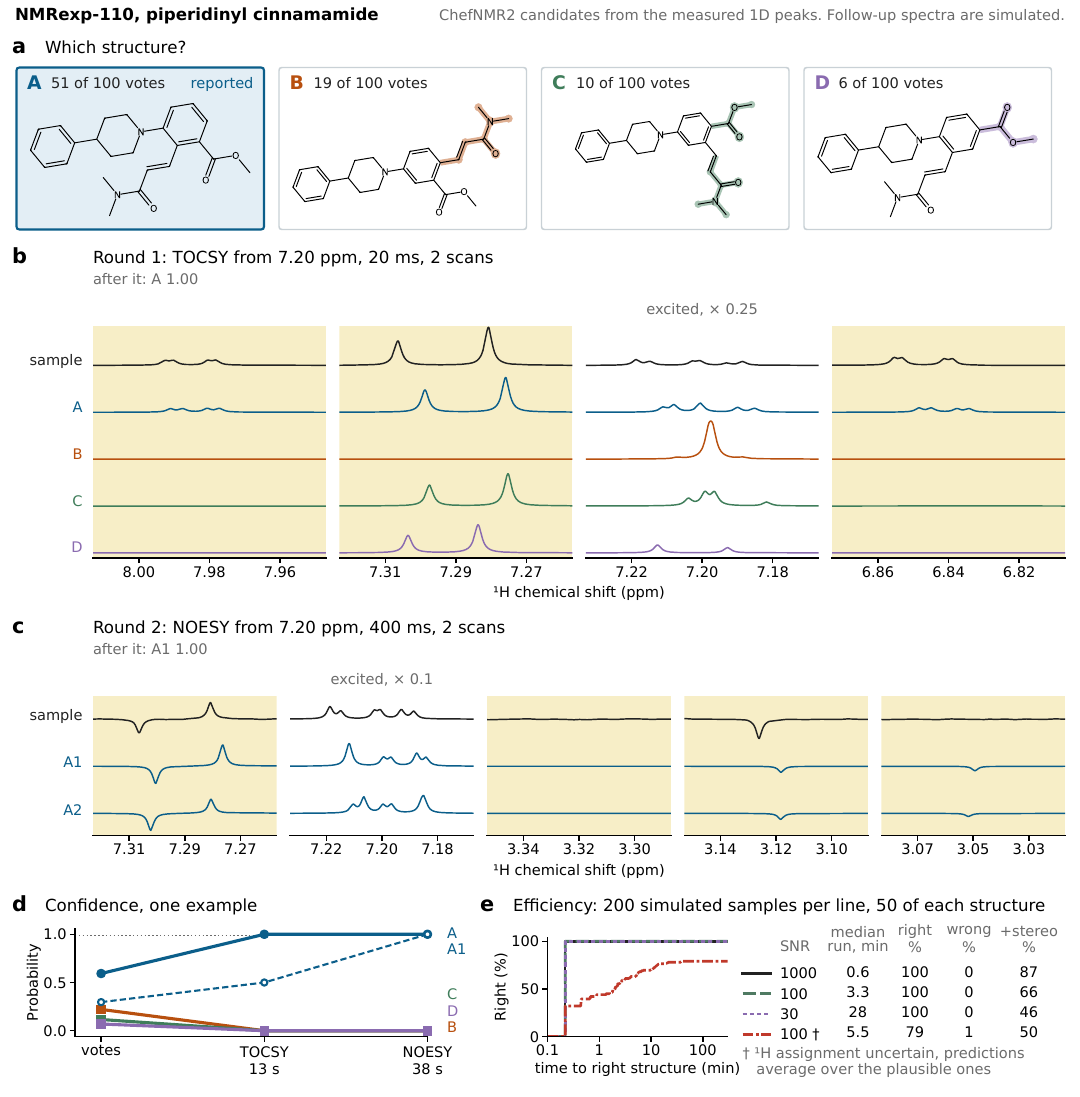}}
\caption{NMRexp-110, piperidinyl cinnamamide. Panels as in Fig.~\ref{fig:first}.}
\end{figure}
\begin{figure}[p]
\makebox[\textwidth][c]{\includegraphics[width=7.2in]{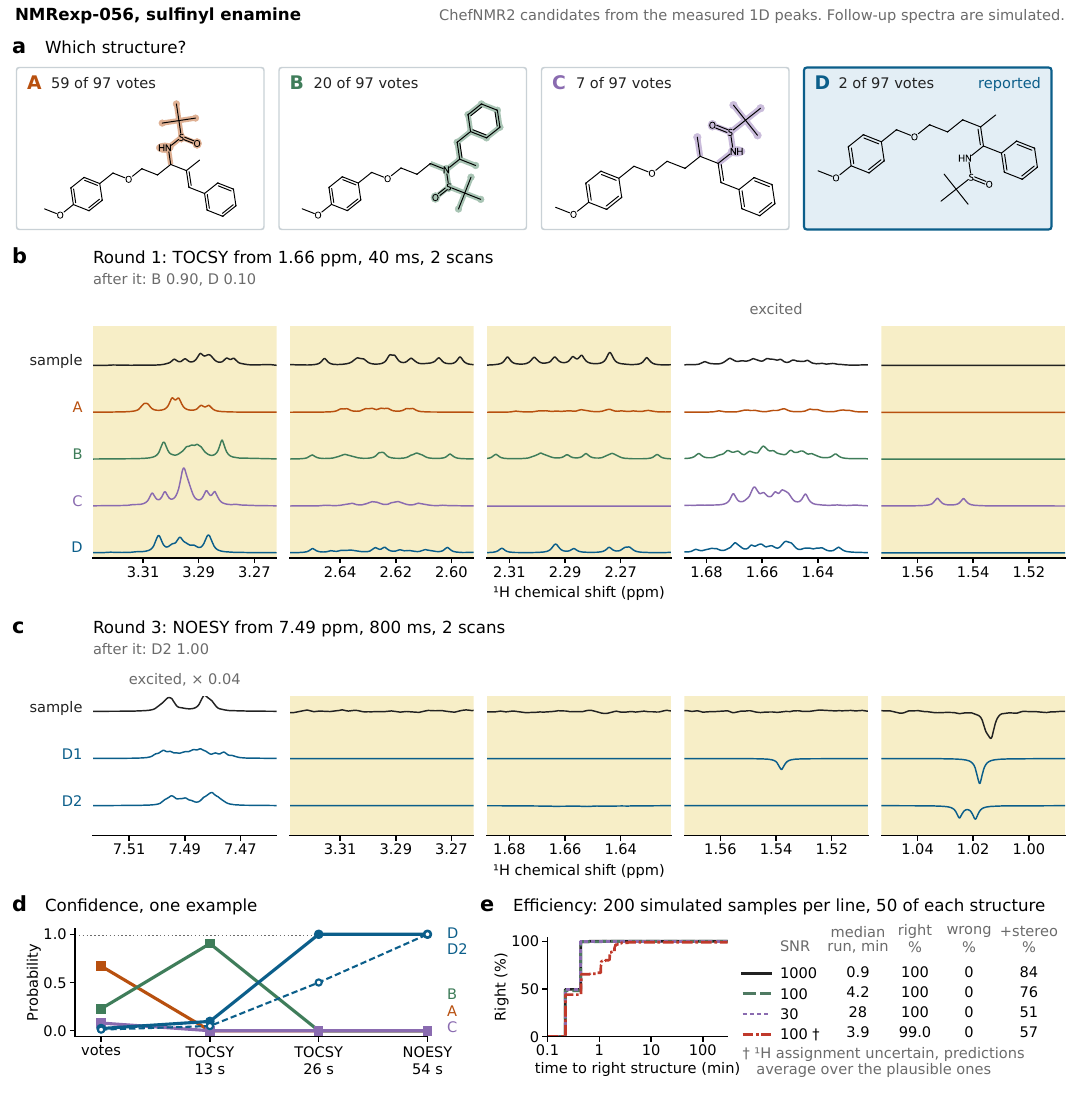}}
\caption{NMRexp-056, sulfinyl enamine. Panels as in Fig.~\ref{fig:first}.}
\end{figure}
\begin{figure}[p]
\makebox[\textwidth][c]{\includegraphics[width=7.2in]{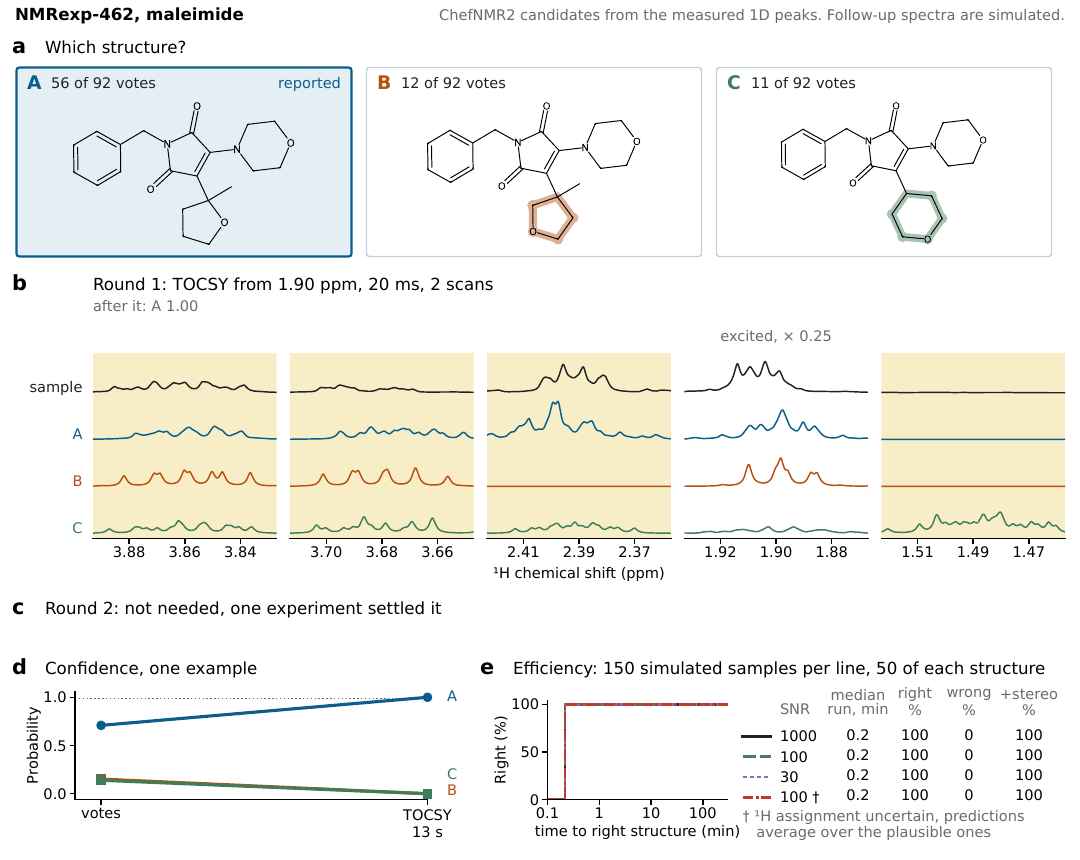}}
\caption{NMRexp-462, maleimide. Panels as in Fig.~\ref{fig:first}.}
\end{figure}
\begin{figure}[p]
\makebox[\textwidth][c]{\includegraphics[width=7.2in]{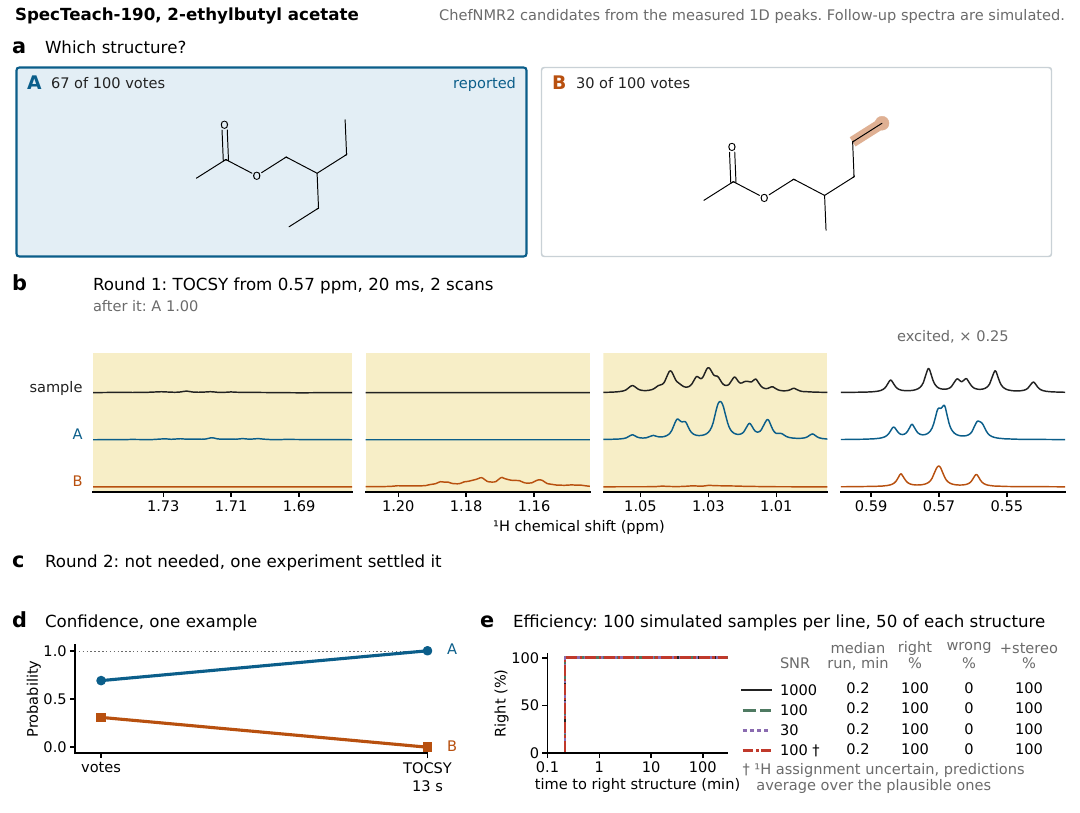}}
\caption{\label{fig:last}SpecTeach-190, 2-ethylbutyl acetate. Panels as in Fig.~\ref{fig:first}.}
\end{figure}
\clearpage
\section{How far the numbers can be trusted}
\label{sec:trust}

\textbf{Intervals.} Table~\ref{tab:intervals} gives two intervals for each mean over the ten cases. The first is the error from the limited number of samples, with the ten cases taken as they are; it is at most 2.3 points. The second is found by resampling the ten cases with replacement and answers a different question: how much the mean could change with ten other molecules of this kind. It is much wider, because single cases differ far more than the sampling error. At SNR 30 the right share runs from 21 to 100\%. A mean over these cases is therefore a summary of ten molecules and not a forecast for the next one. No conclusion of the main text rests on a difference smaller than these intervals. The wrong shares with a known assignment come from 1 to 8 wrong runs in 1,650 per row, so each of them could be up to 1.0\%. The three sensitivities use the same samples and are not independent. For taxane-004 (200 samples per row) the exact 95\% intervals are 91.6--97.9\%, 83.2--92.6\%, and 48.8--63.0\% for the right shares, 0--1.8\% where no run was wrong, 0.1--3.6\% for the 2 wrong runs at SNR 30, and 10.8--21.3\% for the 31 wrong runs of the TOCSY-only loop.

\begin{table}[h]
\caption{\label{tab:intervals}Ten cases: right share in \% with its 95\% interval from the number of samples, 95\% interval when the ten cases are resampled, and range of the single cases; wrong share with the range of the single cases.}
\begin{ruledtabular}
\begin{tabular}{llcccc}
\h{} assignment & SNR & right & cases resampled & single cases & wrong (single cases)\\
\colrule
\multicolumn{6}{l}{\emph{Constitution}}\\
\input{tables/intervals}
\end{tabular}
\end{ruledtabular}
\end{table}

\begin{figure}[h]
\includegraphics[width=\textwidth]{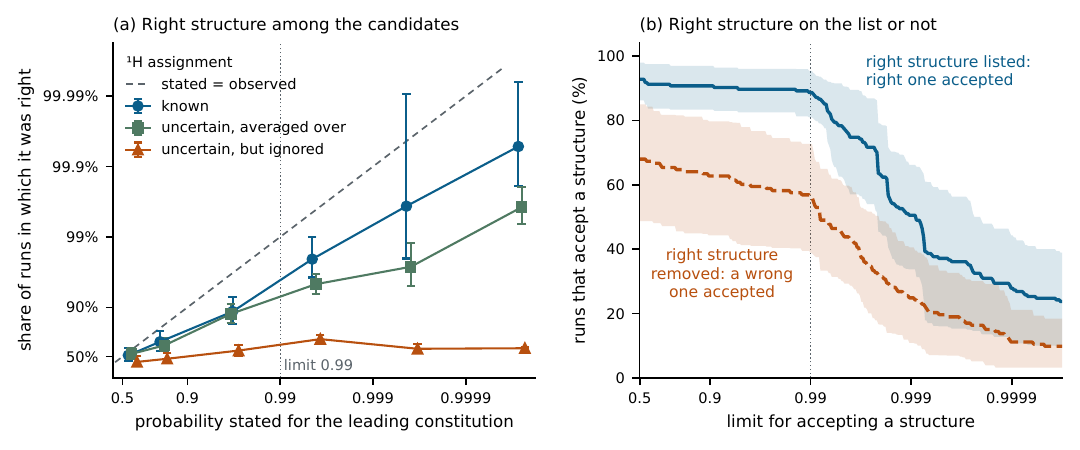}
\caption{\label{fig:calibration}What a stated probability is worth. (a)~Right structure among the candidates: share of runs in which the leading constitution was right, against the probability that the loop gave it at the end; all three SNR together, 4,950 runs per curve. The axes are stretched toward 1 so that each step from 0.9 to 0.99 and to 0.999 has the same length. Bars: exact 95\% binomial intervals. (b)~Share of runs at the end of the loop, without a misfit warning, in which a structure passes a given limit: the right one when it is listed (194 runs), and a wrong one when the right structure has been removed (153 runs). Bands: 95\% intervals from resampling the eight cases. The loop itself stops at 0.99, so higher values are those that it happened to reach.}
\end{figure}

\textbf{What a stated probability is worth.} Figure~\ref{fig:calibration}(a) compares the probability that the loop states with the share of runs in which it is right, for the final state of all 14,850 runs. With a known assignment the structures accepted at 0.99 were right in 4,586 of 4,599 runs, or 99.7\% (99.5--99.8), and with averaged assignments in 4,260 of 4,319, or 98.6\% (98.2--99.0). The loop is thus mildly overconfident: among the runs that ended between 0.99 and 0.999, 97.9\% (96.2--99.0) and 95.3\% (93.6--96.7) were right, against a mean stated value of 99.5\%. Above 0.999 the shares are 99.93\% and 99.4\%. If the assignment is uncertain and this is ignored, the stated probability means nothing: only 63\% of the accepted structures were right, however close to 1 the value was.

This holds only while the right structure is on the list. When it is missing, no candidate can be right, and the useful question is how often a wrong one is accepted all the same. Figure~\ref{fig:calibration}(b) shows this for the runs of Sec.~\ref{sec:none}. A higher limit helps, since at the end of the loop 56\% of these runs pass 0.99 and 25\% pass 0.999, but it also costs right decisions, 89 and 51\%. (With the three further NOESY spectra of rule~B, 31\% and 75\%.) A stated probability therefore says which of the listed structures is best, and not whether the list contains the right one.

\textbf{What a user of the whole chain would see.} The rates above assume that the right structure is listed. The ChefNMR2 list lacked the reported structure for 17 of the 67 screened molecules, 25\% (95\% interval 16--38). If a molecule with a missing structure behaves as in Sec.~\ref{sec:none}, and a molecule with a listed one likewise, the two combine to the estimate in Table~\ref{tab:user}. It is an estimate and not a result, for four reasons. The two rates come from different sets of molecules: absence from the 67 screened, acceptance from eight cases chosen because they are ambiguous. In those cases we removed the right structure by hand, whereas ChefNMR2 misses it for its own reasons, and its candidates may then be further from the truth and easier to reject. For 29 of the 50 screened molecules that had the right structure, only one candidate had 5\% of the votes or more, and the loop would have had little to do. All spectra are simulated. The intervals in the table combine the errors of the two rates and do not cover these assumptions.

\begin{table}[h]
\caption{\label{tab:user}Estimated outcome for a user who takes the ChefNMR2 list as it comes, in \% of samples, with 95\% intervals. Rules as in Table~\ref{tab:none}.}
\begin{ruledtabular}
\begin{tabular}{lcccc}
Rule & right accepted & wrong accepted & no answer & wrong among accepted\\
\colrule
A: 0.99 & 66 (54--77) & 15 (9--25) & 18 & 19 (11--30)\\
D: B and C together & 56 (45--66) & 8 (3--14) & 36 & 12 (5--22)\\
\end{tabular}
\end{ruledtabular}
\end{table}

\textbf{Noise in the ranking of experiments.} The EIG is itself estimated from a limited number of imagined results ($S=600$ in the introductory examples, $S=150$ in the ten cases), so the ranking could in principle be decided by chance. For the worked example of the main text it is not: the standard error is 0.25\% (median) and at most 0.74\% of the EIG near the top of the menu, well inside the 2\% window of the tie-break. The tie there is real, with 17 of 25 experiments within 10\% of the best.

In the ten cases the top of the ranking often lies within the noise. We replayed 262 stored decisions (the first three samples of each case and SNR, known assignment, up to three steps per stage) and repeated each ranking 60 times with new imagined results. The standard error of the leading EIG was 7.6\% in the median, and in 63\% of the decisions the lead of the best experiment over the second was less than twice its standard error. The noise costs little, because experiments that cannot be told apart in the ranking are also nearly equally good: repeats chose the same experiment 80\% of the time, and the experiment chosen gave on average 3.3\% fewer bits per minute than the best one, against 64\% fewer for an experiment drawn at random. The group at the top is small, in the median 2 of 26 experiments within 10\% of the best, so the ranking does more than avoid poor experiments. The exception is decisions with less than 0.1~bit to gain, where the standard error is 31\% and the loss 12\%.

There is also a bias. To save time, the ten-case loop ranks experiments with 60 to 300 of the 1,000 to 1,600 parameter draws per candidate. This is enough at the first step, but after a TOCSY experiment few of these draws still fit the data, and the EIG of the next TOCSY experiments is overestimated, by a factor of 1.5 in the median of 73 such decisions (95\% range 1.1 to 2.1); ranked with all draws, the chosen experiment reached 77\% (70 to 83\%) of the best rate, against 94\% in the other 189 decisions and 89\% over all 262. The EIG of a late step should therefore be read as a ranking and not as a forecast. The ranking with averaged assignments was not tested in this way. Neither effect enters the update: the update uses all draws and holds for whichever experiment was measured; the sampling error of the probabilities themselves is given below. They cost spectrometer time, so a better ranking would, if anything, need less. Separately from this noise, ranking by information per minute can put a short but almost uninformative experiment first and so end a run too early (Sec.~\ref{sec:alg}).

\textbf{What the rule and the estimator cannot see.} Both were tested on a control in which a candidate is duplicated exactly, so that no experiment of any kind can tell the twins apart and any probability above 0.5 for one of them is an artifact. Taxane-004 was twinned into two identical pairs and run at SNR 1000. A NOESY-only menu passed 0.99 in 2 of 100 runs, both times for the wrong twin. A TOCSY-only menu, run eight times, reached 0.89 at its highest. The mean probabilities on the true structure were 0.44 and 0.67. A first series of eight NOESY-only runs had stayed below 0.96, which was luck. The rule scores whole structures, and nothing in it checks that the experiments run could separate them, so it can cross the threshold by chance. A loop should therefore stop on the question its experiments can answer, which for a constitution-only menu means the probability of the constitution and not of the structure.

The estimator shows the same effect in small. On the same twinned taxane-004, where the honest gain is 1~bit, the per-candidate estimate of the best experiment adds a spurious 0.064~bit for TOCSY and 0.056~bit for NOESY, while the constitution-level estimate is 1.000 for both. The loosely constrained parameters of a particle, such as distances and the correlation time, are then counted as information about the candidate. The update uses all draws, but it is a sum over a finite number of them, so the probabilities have a sampling error too, as the twins show. It is measured next.

\textbf{Convergence of the probabilities.} We measured this error in two ways. First, with the assignment known, the stored data of the runs on samples of the reported structure were analyzed again with five independent sets of parameter draws, one of them the original (seven of the ten cases, 1,050 runs). The standard deviation of the final log-odds between the reported constitution and its strongest rival was 1.3 natural-log units in the median, where going from even odds to 0.99 takes 4.6. In five cases this hardly matters, because the odds are mostly far beyond the limit: at most about 6\% of the accepted runs were undecided with another set. In the two hardest, NMRShiftDB2-289 and NMRShiftDB2-247, it does: at the end of a run the median effective number of TOCSY draws that still fitted the data was only about 3 of 1,000, and of the runs accepted with the original draws, 30 and 52\% were undecided with another set. This comparison is strict, because the runs had stopped when the original set passed 0.99, whereas with another set the loop would have measured on. Three of the 5,250 analyses accepted a wrong constitution. Second, the whole study was therefore repeated for all ten cases with a new set of draws and the same samples and noise, with the loop free to choose and stop. With the assignment known, the shares of right constitutions were 97.8, 92.9, and 85.8\% at SNR 1000, 100, and 30, against 97.8, 93.1, and 85.2\% with the original draws, with 0.30, 0.50, and 0.30\% wrong, against 0.35, 0.50, and 0.10\%; the shares of right full structures were 91.0, 79.0, and 62.3\%, against 91.7, 80.6, and 62.2\%. Single runs are less stable: 2.0, 5.8, and 5.2\% ended with another outcome (up to 35\% for NMRShiftDB2-289 at SNR 100), but at most 0.40\% accepted a different constitution. Not all of this comes from the draws, since a repeat of NMRShiftDB2-289 with the original ones in the present code already changed 0, 5, and 15\% of its runs. With averaged assignments, the shares of right constitutions were 92.6, 87.2, and 78.6\%, against 93.2, 87.2, and 79.6\%, with 1.5, 1.3, and 0.3\% wrong, against 1.6, 1.5, and 0.5\%; the 95\% range of every difference in the right share includes zero (together they span $-2.6$ to 1.6 points). The shares of right full structures were 80.9, 69.1, and 51.6\%, against 81.6, 67.8, and 52.2\%. Here 8.7, 11.5, and 10.9\% of the single runs ended with another outcome, and 1.7, 1.5, and 0.2\% accepted a different constitution. The least stable case is NMRShiftDB2-064, where 32 to 38\% of the runs changed; its wrong share at SNR 1000 is 9.5 to 10\% with both sets. A repeat with the original draws in the present code changed 3, 13, and 19\% of these runs for NMRShiftDB2-289, against 5, 30, and 27\% with new draws. The rates in this work are thus reproducible, while a single accepted structure should be confirmed with a second set of draws, and cases in which few draws survive need more of them or a resampling step.

\textbf{Analyses added after seeing data.} The rules for the tests in this work were fixed before the runs, with the following exceptions.
\begin{enumerate}
\setlength{\itemsep}{0pt}
\item Stress test (Tables~\ref{tab:stressten} and~\ref{tab:stresstenst}): the row in which only the variable couplings are wrong was added after the first case.
\item Choice of experiments (Table~\ref{tab:policy}): the random row with the same scans as the loop was added after the first four cases, because the two planned random rows were too weak as opponents.
\item Averaging over assignments (Sec.~\ref{sec:assign}): the number of TOCSY draws was raised from 1,000 to 4,000 after overconfident wrong decisions for NMRShiftDB2-064.
\item Taxane-004 (Sec.~\ref{sec:taxane}) and, for the ten cases (Sec.~\ref{sec:ten}), the main runs, the stress test, the choice of experiments, the test of more ring shapes, the runs with the right structure missing, the tests with relaxation, the replay of the ranking, and the test of convergence: the runs were repeated after the names of the two protons in CH$_2$ groups had been corrected.
\item Correlation time (Sec.~\ref{sec:models}): its range was widened from 30\% to a factor of two after wrong decisions in stress tests.
\item Missing structure (Sec.~\ref{sec:none}): the runs were repeated after an error in the baseline fit of the reader was corrected. This raised the share of wrong structures accepted under rules A and D from 54 and 20\% to 56 and 25\%. With the corrected proton names the shares are 56 and 27\%.
\item Worked example of the main text: the sensitivity, the minimum of eight scans, and the 2\% tie-break were chosen so that the deciding peak can be seen.
\item J-053 (Sec.~\ref{sec:real}): the allowance for a misleading whole spectrum was added after the first result. It lowers the odds; without it the cumulative ln (Bayes factor) is 6.6, 15.6, and 22.4 instead of 5.2, 11.2, and 17.1. The two corrected inputs and the whole test of the configuration at C7 also came after the first result.
\item AJK-070 (Sec.~\ref{sec:real}): the fits of the line shapes and the analysis with couplings from density-functional theory were both added after the spectra had been seen. The second reverses the preference, from 0.69 for the wrong isomer to 0.87 for the accepted one. It is exploratory and carries no weight in our conclusions: the result of this test is the planned analysis, which is undecided and leans to the wrong isomer.
\end{enumerate}

%% file: tables/votes.tex
NMRShiftDB2-064 & lignan lactone & \textbf{20}, 17, 12, 6 & 67 & 1 & 16 & 200\\
NMRShiftDB2-204 & acetyl octalin diol & 30, \textbf{24}, 8 & 87 & 2 & 12 & 150\\
NMRShiftDB2-289 & dihydrofuran ester & \textbf{54}, 31 & 97 & 1 & 2 & 100\\
NMRShiftDB2-257 & zerumbone & 25, 13, \textbf{5}, 4 & 73 & 3 & 16 & 200\\
NMRShiftDB2-247 & altenuene-type lactone & 41, \textbf{17}, 8, 6 & 97 & 2 & 7 & 200\\
NMRexp-480 & OCF$_3$-benzylamine & 50, 28, \textbf{22} & 100 & 3 & 3 & 150\\
NMRexp-110 & piperidinyl cinnamamide & \textbf{51}, 19, 10, 6 & 100 & 1 & 8 & 200\\
NMRexp-056 & sulfinyl enamine & 59, 20, 7, \textbf{2} & 97 & 6 & 12 & 200\\
NMRexp-462 & maleimide & \textbf{56}, 12, 11 & 92 & 1 & 3 & 150\\
SpecTeach-190 & 2-ethylbutyl acetate & \textbf{67}, 30 & 100 & 1 & 2 & 100

%% file: tables/outcomes.tex
NMRShiftDB2-064 & 96/0.5/3.5 & 95/0.5/4.5 & 80.5/0/19.5\\
NMRShiftDB2-204 & 100/0/0 & 100/0/0 & 100/0/0\\
NMRShiftDB2-289 & 95/1/4 & 70/4/26 & 21/1/78\\
NMRShiftDB2-257 & 100/0/0 & 100/0/0 & 100/0/0\\
NMRShiftDB2-247 & 87/2/11 & 65.5/0.5/34 & 52.5/0/47.5\\
NMRexp-480 & 100/0/0 & 100/0/0 & 98/0/2\\
NMRexp-110 & 100/0/0 & 100/0/0 & 100/0/0\\
NMRexp-056 & 100/0/0 & 100/0/0 & 100/0/0\\
NMRexp-462 & 100/0/0 & 100/0/0 & 100/0/0\\
SpecTeach-190 & 100/0/0 & 100/0/0 & 100/0/0\\
\colrule
Mean & 97.8/0.35/1.9 & 93.1/0.50/6.5 & 85.2/0.10/14.7

%% file: tables/stereo.tex
NMRShiftDB2-064 & 69.5/1 & 1.6 & 43.5/0.5 & 12 & 9/0 & 54 & 18.5/10 & 9.2\\
NMRShiftDB2-204 & 99.3/0 & 0.6 & 94.7/0 & 2.4 & 74/0 & 18 & 64.7/5.3 & 3.6\\
NMRShiftDB2-289 & 95/1 & 1.3 & 70/4 & 8.2 & 21/1 & 42 & 72/6 & 7.2\\
NMRShiftDB2-257 & 96.5/0 & 1.0 & 93/0 & 2.4 & 76.5/0 & 18 & 66/2 & 3.9\\
NMRShiftDB2-247 & 86.5/2 & 1.0 & 62.5/0.5 & 4.4 & 46/0 & 19 & 59.5/0 & 4.6\\
NMRexp-480 & 100/0 & 0.4 & 100/0 & 0.4 & 98/0 & 0.4 & 90/0.7 & 0.7\\
NMRexp-110 & 87/0 & 0.6 & 66.5/0 & 3.3 & 46.5/0 & 28 & 50.5/3.5 & 5.5\\
NMRexp-056 & 83.5/0.5 & 0.9 & 76/1 & 4.2 & 51/0 & 28 & 57/1.5 & 3.9\\
NMRexp-462 & 100/0 & 0.2 & 100/0 & 0.2 & 100/0 & 0.2 & 100/0 & 0.2\\
SpecTeach-190 & 100/0 & 0.2 & 100/0 & 0.2 & 100/0 & 0.2 & 100/0 & 0.2\\
\colrule
Mean & 91.7/0.45 &  & 80.6/0.60 &  & 62.2/0.10 &  & 67.8/2.90 & 

%% file: tables/stress_ten.tex
As predicted & 97.8/0.4/1.9 & 93.1/0.5/6.5 & 85.2/0.1/14.7 & 87.2/1.5/11.3\\
All vicinal $J$ wrong by 3 Hz & 95.1/3.0/2.0 & 88.9/3.1/8.0 & 82.8/2.5/14.7 & 82.8/4.8/12.4\\
Variable vicinal $J$ wrong by 3 Hz$^{\rm a}$ & 97.4/0.7/1.9 & 92.0/0.9/7.2 & 85.3/0.2/14.6 & 86.8/1.8/11.5\\
Another predicted conformer & 97.7/0.6/1.8 & 93.8/0.5/5.7 & 86.7/0.3/13.1 & 86.5/1.9/11.6\\
Distances wrong, $\tau_c$ doubled & 94.7/0.8/4.6 & 90.0/0.8/9.2 & 84.1/0.4/15.6 & 82.9/3.0/14.2\\
High-energy shape, in the predictions & 97.9/0.8/1.4 & 95.3/0.8/3.9 & 86.9/0.3/12.9 & 87.4/2.8/9.8\\
High-energy shape, not in the predictions & 97.2/1.6/1.2 & 94.2/1.1/4.7 & 86.4/0.3/13.3 & 85.9/2.6/11.5\\
All $J$, conformer, and distances wrong & 91.5/4.7/3.8 & 88.0/4.0/8.0 & 81.9/2.9/15.2 & 80.0/6.2/13.8

%% file: tables/stress_ten_stereo.tex
As predicted & 91.7/0.5 & 80.6/0.6 & 62.2/0.1 & 67.8/2.9\\
All vicinal $J$ wrong by 3 Hz & 89.4/2.9 & 76.8/3.1 & 60.9/2.4 & 65.4/5.1\\
Variable vicinal $J$ wrong by 3 Hz$^{\rm a}$ & 91.9/0.8 & 79.8/1.0 & 63.2/0.2 & 69.2/2.2\\
Another predicted conformer & 88.6/0.8 & 79.0/1.2 & 62.1/0.4 & 65.7/4.0\\
Distances wrong, $\tau_c$ doubled & 83.3/1.2 & 71.2/1.3 & 57.7/0.8 & 59.4/6.0\\
High-energy shape, in the predictions & 87.0/1.7 & 76.5/1.5 & 59.6/0.6 & 62.8/7.0\\
High-energy shape, not in the predictions & 79.1/9.3 & 73.4/6.7 & 58.0/2.6 & 60.0/9.3\\
All $J$, conformer, and distances wrong & 77.4/6.0 & 67.5/5.1 & 53.1/3.7 & 55.6/9.4

%% file: tables/policy_known.tex
Adaptive (the loop) & 97.8/0.4/1.9 & 0.66 & 93.1/0.5/6.5 & 1.9 & 85.2/0.1/14.7 & 6.9\\
Random experiment, same scans$^{\rm a}$ & 96.9/1.0/2.1 & 1.4 & 86.1/0.5/13.5 & 4.7 & 75.6/0.3/24.1 & 10\\
Random experiment, best scans & 66.1/1.0/32.9 & 13 & 62.6/0.9/36.5 & 31 & 59.2/0.3/40.5 & 37\\
Random experiment and scans & 59.8/0.6/39.6 & 65 & 57.7/0.5/41.8 & 65 & 54.9/0.4/44.7 & 71\\
Fixed set, equal time & 95.0/0.3/4.7 & 5.0 & 82.1/1.2/16.7 & 7.3 & 75.0/1.8/23.2 & 20\\
Fixed set, 2$\times$ the time & 95.0/0.3/4.7 & 5.0 & 86.3/0.6/13.1 & 11 & 78.1/1.1/20.8 & 34\\
Fixed set, 4$\times$ the time & 95.1/0.3/4.6 & 5.2 & 89.6/0.4/10.0 & 18 & 82.1/0.5/17.4 & 55\\
Fixed set, 8$\times$ the time & 96.3/0.3/3.4 & 6.9 & 91.8/0.3/7.9 & 29 & 85.3/0.2/14.5 & 92\\
Fixed set, 16$\times$ the time & 96.7/0.3/3.1 & 12 & 94.1/0.4/5.5 & 51 & 89.2/0.4/10.4 & 163

%% file: tables/policy_averaged.tex
Adaptive (the loop) & 93.2/1.6/5.2 & 0.83 & 87.2/1.5/11.3 & 2.2 & 79.6/0.5/20.0 & 6.4\\
Random experiment, same scans$^{\rm a}$ & 94.9/4.5/0.6 & 1.6 & 80.2/2.4/17.4 & 5.0 & 68.3/1.1/30.6 & 10\\
Random experiment, best scans & 65.5/1.9/32.6 & 32 & 61.0/1.8/37.2 & 36 & 55.0/0.7/44.3 & 37\\
Random experiment and scans & 56.7/0.9/42.4 & 72 & 53.6/1.0/45.4 & 74 & 51.6/1.0/47.5 & 75\\
Fixed set, equal time & 93.3/1.9/4.8 & 5.0 & 75.9/2.5/21.7 & 7.2 & 72.6/2.9/24.6 & 21\\
Fixed set, 2$\times$ the time & 93.3/1.9/4.8 & 5.0 & 81.1/1.9/17.0 & 12 & 76.2/2.6/21.2 & 37\\
Fixed set, 4$\times$ the time & 93.8/1.7/4.5 & 5.3 & 86.8/1.8/11.4 & 20 & 81.0/2.1/16.9 & 65\\
Fixed set, 8$\times$ the time & 94.7/1.7/3.6 & 8.1 & 90.4/1.9/7.7 & 34 & 85.8/1.9/12.3 & 114\\
Fixed set, 16$\times$ the time & 95.0/1.7/3.4 & 14 & 93.0/2.0/5.0 & 61 & 90.5/2.0/7.4 & 202

%% file: tables/shapes_removed.tex
As in the rest of this work & 79.1/9.3 & 73.4/6.7 & 60.0/9.3\\
The same shapes, 4,000 draws & 80.5/8.1 & 72.6/6.8 & 61.1/6.6\\
More force-field minima & 77.4/5.7 & 69.7/5.0 & 59.4/6.2\\
More minima and distorted shapes & 79.2/3.4 & 70.6/4.0 & 57.9/5.6

%% file: tables/shapes_aspredicted.tex
As in the rest of this work & 91.7/0.5 & 80.6/0.6 & 67.8/2.9\\
The same shapes, 4,000 draws & 91.5/0.1 & 78.7/0.3 & 69.2/0.9\\
More force-field minima & 90.2/0.2 & 77.0/0.3 & 68.3/0.9\\
More minima and distorted shapes & 89.5/0.3 & 76.3/0.4 & 64.3/1.6

%% file: tables/assignment.tex
NMRShiftDB2-064 & 29/55.5/15.5 & 27/49.5/23.5 & 30/40.5/29.5 & 74.5/9.5/16 & 72.5/5/22.5 & 60.5/2/37.5\\
NMRShiftDB2-204 & 45.3/54/0.7 & 43.3/56.7/0 & 42.7/52.7/4.7 & 98/0.7/1.3 & 99.3/0.7/0 & 98.7/0/1.3\\
NMRShiftDB2-289 & 84/11/5 & 70/16/14 & 34/13/53 & 94/2/4 & 72/6/22 & 42/2/56\\
NMRShiftDB2-257 & 66/33/1 & 64.5/33/2.5 & 61.5/27.5/11 & 96/0.5/3.5 & 93.5/1.5/5 & 90.5/0.5/9\\
NMRShiftDB2-247 & 81.5/10/8.5 & 61.5/9/29.5 & 45.5/10/44.5 & 89.5/0/10.5 & 67/0/33 & 55/0/45\\
NMRexp-480 & 79.3/20.7/0 & 78.7/20/1.3 & 78/19.3/2.7 & 91.3/2/6.7 & 90/0.7/9.3 & 85.3/0/14.7\\
NMRexp-110 & 35/65/0 & 35.5/64.5/0 & 39.5/60.5/0 & 90/1.5/8.5 & 79/1/20 & 64/0/36\\
NMRexp-056 & 63/36.5/0.5 & 67/32/1 & 64.5/32/3.5 & 98.5/0/1.5 & 99/0/1 & 99.5/0/0.5\\
NMRexp-462 & 78/22/0 & 78/22/0 & 78.7/21.3/0 & 100/0/0 & 100/0/0 & 100/0/0\\
SpecTeach-190 & 72/28/0 & 71/29/0 & 85/15/0 & 100/0/0 & 100/0/0 & 100/0/0\\
\colrule
Mean & 63.3/33.6/3.1 & 59.7/33.2/7.2 & 55.9/29.2/14.9 & 93.2/1.6/5.2 & 87.2/1.5/11.3 & 79.6/0.5/20.0

%% file: tables/intervals.tex
known & 1000 & $97.8\pm0.7$ & 95--100 & 87--100 & 0.35 (0--2)\\
 & 100 & $93.1\pm1.2$ & 84--100 & 66--100 & 0.50 (0--4)\\
 & 30 & $85.2\pm1.2$ & 67--99 & 21--100 & 0.10 (0--1)\\
averaged over & 1000 & $93.2\pm1.1$ & 88--97 & 75--100 & 1.62 (0--10)\\
 & 100 & $87.2\pm1.5$ & 79--95 & 67--100 & 1.48 (0--6)\\
 & 30 & $79.6\pm1.7$ & 66--92 & 42--100 & 0.45 (0--2)\\
ignored & 1000 & $63.3\pm2.2$ & 51--74 & 29--84 & 33.6 (10--65)\\
 & 100 & $59.7\pm2.3$ & 48--70 & 27--79 & 33.2 (9--65)\\
 & 30 & $55.9\pm2.3$ & 44--68 & 30--85 & 29.2 (10--61)\\
\colrule
\multicolumn{6}{l}{\emph{Full structure, with relative configuration}}\\
known & 1000 & $91.7\pm1.2$ & 85--97 & 70--100 & 0.45 (0--2)\\
 & 100 & $80.6\pm1.7$ & 69--92 & 44--100 & 0.60 (0--4)\\
 & 30 & $62.2\pm1.8$ & 43--81 & 9--100 & 0.10 (0--1)\\
averaged over & 1000 & $81.6\pm1.6$ & 69--92 & 34--100 & 2.30 (0--11)\\
 & 100 & $67.8\pm1.9$ & 53--82 & 19--100 & 2.90 (0--10)\\
 & 30 & $52.2\pm1.9$ & 34--72 & 7--100 & 0.52 (0--2)\\
ignored & 1000 & $53.3\pm2.1$ & 37--69 & 11--84 & 35.8 (11--72)\\
 & 100 & $46.8\pm2.1$ & 30--63 & 7--79 & 32.8 (15--67)\\
 & 30 & $39.5\pm2.0$ & 23--58 & 4--85 & 23.3 (13--53)\\